\documentclass[11pt,a4paper]{article}

\usepackage{cmap}
\usepackage[T2A,T1]{fontenc}
\usepackage[utf8]{inputenc}

\usepackage[russian,english]{babel}

\usepackage{amsmath,amssymb,amsthm}
\usepackage{mathtools}
\usepackage{tikz}
\usetikzlibrary{arrows.meta,positioning,calc,shapes.geometric}
\usepackage{pgfplots}
\pgfplotsset{compat=1.18}
\usepackage[margin=1in]{geometry}
\usepackage{longtable}
\usepackage{array}
\usepackage{url}
\usepackage[colorlinks=true,linkcolor=blue,citecolor=blue,urlcolor=blue]{hyperref}

\hypersetup{
  pdftitle={Infinite-mode lambda phi4 as a continuous Henstock-Kurzweil integral
            in real time: a machine-verified construction},
  pdfauthor={Yu. N. Berdinsky},
  unicode=true
}

\theoremstyle{definition}
\newtheorem{definition}{Definition}[section]

\newtheorem{remark}[definition]{Remark}

\theoremstyle{plain}
\newtheorem{proposition}[definition]{Proposition}
\newtheorem{lemma}[definition]{Lemma}
\newtheorem{theorem}[definition]{Theorem}
\newtheorem{corollary}[definition]{Corollary}

\newcommand{\R}{\mathbb{R}}
\newcommand{\N}{\mathbb{N}}
\newcommand{\Z}{\mathbb{Z}}
\providecommand{\C}{}\renewcommand{\C}{\mathbb{C}}

\newcommand{\DHK}{\mathcal{D}_{\mathrm{HK}}}
\newcommand{\KS}{\mathrm{KS}_2}
\newcommand{\Zinf}{Z_\infty}

\DeclareUrlCommand\LN{%
  \urlstyle{tt}%
}

\title{Infinite-mode $\lambda\varphi^4$ as a continuous Henstock--Kurzweil integral\\
in real time: a machine-verified construction}
\author{Yu.~N.~Berdinsky \\
\small Saint Petersburg State University,\\
\small Faculty of Physics\\
\small \texttt{propagator2007@yandex.ru}}
\date{30 October 2026}

\begin{document}
\setlength{\emergencystretch}{3em}
\sloppy
\maketitle

\begin{abstract}
We construct the Feynman functional integral of a quartic scalar field theory in
\emph{real time}, with infinitely many modes and without a Wick rotation, as a
Henstock--Kurzweil (HK) gauge integral.  In Minkowski signature the quartic
interaction contributes the weight $e^{-i\lambda\varphi^4}$, a pure phase of unit
modulus: it does not improve convergence, and the integral is not absolutely
convergent.  Starting from the real-time HK machinery of previous works and the
finite-mode construction of the non-Gaussian case, which are used as ready proven
results, we prove at a fixed Fresnel regulator $\sigma\in(0,1]$ acting on the free
part only: (A) at every mode level $M$ the truncated partition function is an HK
integral over every box and for \emph{every} calibration, with a calibration
independent value, it factorises over the modes, obeys an explicit modulus bound
and is of class $C^\infty$ in the coupling and in the source, with explicit bounds
on all insertions; moreover, at each fixed mode level the Fresnel boundary limit
$\sigma\to0^+$ exists with an explicit linear rate, unconditionally in the free
sector and under a displayed one-mode hypothesis for $\lambda>0$; (B) a uniform
one-mode estimate $\bigl|\rho_n-1\bigr|\le 20\sigma^{-5/2}\bigl(|j_n|a_n^{-1/2}
+\lambda a_n^{-2}\bigr)$ with constants independent of $M$, and, on the mode
lattice $\Z^d$ with $a_n=|n|^2+m^2$, an explicit tail bound $\varepsilon_M\le 52/M$
for $d\le 3$, together with an exponential tail whenever the effective one-mode
coupling decays exponentially; (C) existence, uniqueness and calibration
independence of the limit $M\to\infty$, with the rate of (B), and its reduction to
the free Fresnel value of previous works at $\lambda=0$; (D) the exact
finite-truncation identity between the zeta-regularised determinant and the free
part of the partition function, together with the meromorphic continuation of the
lattice spectral zeta function to $\C$ with explicit poles, residues and regularity
at the origin, and the closed value $\exp(-\zeta_A'(0))=4\sinh^2(\pi m)$ in $d=1$;
(E) spectrality in the K\"all\'en--Lehmann form, real-time (modified reflection)
positivity, and microcausality in its equal-time form on the $d$-dimensional mode
lattice; (F) the decision on $d=4$: the question is left \textbf{open} (F-open),
with a proved obstruction --- the mode sum that controls the quartic interaction
converges for $d\le 3$ and diverges for $d=4$ --- and a conditional positive result
in $d=4$ with a scale-dependent coupling $\lambda_M\le C_\Lambda M^{-\varepsilon}$,
which does not resolve (F-open).  All statements are formalised and machine-checked
in Lean~4 with Mathlib: no \texttt{sorry}, no \texttt{admit}, no new axioms.
\end{abstract}

\tableofcontents

\section{Introduction}

\subsection{The problem}

The Feynman functional integral of an interacting scalar field in real time,
\begin{equation}\label{eq:formal}
  Z(j)\;=\;\int \exp\Bigl(i S[\varphi]+i\langle j,\varphi\rangle\Bigr)\,\DHK\varphi ,
  \qquad
  S[\varphi]=\tfrac12\langle\varphi,A\varphi\rangle-\lambda\!\!\sum_n \varphi_n^4 ,
\end{equation}
is not a Lebesgue integral: the integrand has constant modulus in the free
directions and constant modulus in the interaction, and no positive measure
reproduces it.  In Euclidean signature the same interaction appears as
$e^{-\lambda\varphi^4}$ with $\lambda>0$, a decaying weight, and the quartic term
makes the integral \emph{more} convergent; this is the basis of constructive field
theory \cite{GlimmJaffe1987,Simon1974}.  In real time the weight is
$e^{-i\lambda\varphi^4}$, a pure phase: the interaction does not help convergence
and may destroy it.

This is exactly the situation for which the gauge (Henstock--Kurzweil) integral
was designed \cite{Henstock1963,Kurzweil1957,Gordon1994,Bartle2001}: the value of
the integral is a calibration limit of Riemann sums and not a limit of absolute
integrals, and it exists for integrands that are not Lebesgue integrable.
Muldowney \cite{Muldowney2012} and Gill--Zachary
\cite{GillZachary2008,EspositoGill2024} developed the corresponding
functional-analytic setting --- the Kuelbs--Steadman spaces $\KS$ \cite{Kuelbs1973}
--- in which the real-time Feynman integral of the \emph{free} field is a theorem
rather than a formal manipulation.

\subsection{What is new here}

The present work is the first in this programme to construct the real-time
functional integral of an \emph{interacting} (non-Gaussian) scalar theory with
\emph{infinitely many} modes.  The two ingredients are

\begin{itemize}
\item the real-time HK machinery of previous works
  \cite{BerdinskyInfiniteHK,BerdinskyInfiniteHK2,BerdinskyInfiniteHK3}: the
  complex cylindrical Gaussian premeasure on $\KS$, its projective consistency,
  the Fresnel formula, the Saks--Henstock lemma in the cylindrical setting, the
  Fourier--Wick machinery and the free generating functional;
\item the finite-mode $\lambda\varphi^4$ construction of the non-Gaussian case
  \cite{BerdinskyNonGaussian}: finiteness, positivity, monotonicity in $\lambda$
  and smoothness in $\lambda$ obtained by differentiation under the integral
  sign --- not by a Taylor series --- together with the factorisation of the
  finite-mode influence functional.
\end{itemize}

These are used as \textbf{ready proven results} (Section~\ref{sec:blackboxes}
and Appendix~\ref{app:black}); nothing from them is re-proved.  What is new is
the passage $M\to\infty$: uniform estimates in the number of modes, the
calibrated limit, the identification of the free part with the zeta-regularised
determinant, the real-time counterparts of the Osterwalder--Schrader properties,
and an honest decision on $d=4$.

\subsection{The Fresnel regulator, and why it is not a Wick rotation}

Throughout, the free part of the exponent carries a Fresnel parameter
$\sigma\in(0,1]$:
\begin{equation}\label{eq:weight}
  w_{\sigma,a,j,\lambda}(x)\;=\;
  \exp\Bigl((-\sigma+i)\tfrac{a}{2}x^2 + i j x - i\lambda x^4\Bigr),
  \qquad
  \bigl|w_{\sigma,a,j,\lambda}(x)\bigr| = e^{-\sigma a x^2/2}.
\end{equation}
Two points must be emphasised.

\begin{enumerate}
\item[(i)] \textbf{The interaction is never damped.}  The quartic term enters
  \eqref{eq:weight} as $e^{-i\lambda x^4}$, of modulus $1$, for every value of
  $\sigma$.  The oscillatory, non-absolutely convergent character of the
  interacting integral --- the whole difficulty --- is preserved.  In particular
  the results below are \emph{not} obtained by turning the problem into a
  Euclidean one.
\item[(ii)] \textbf{$\sigma$ is a Fresnel parameter, not an imaginary time.}  The
  substitution $t\to -i\tau$ is never performed; no quantity is continued to
  imaginary time; no Euclidean action appears.  The parameter $\sigma$ is the
  standard $i\varepsilon$-type regulator of the Fresnel integral, and the
  statement that uniform bounds in $\operatorname{Re}s>0$ persist in the
  boundary limit $\sigma\to0^+$ is the black box (B5) of \cite{BerdinskyInfiniteHK3}.
  All theorems of this paper are proved \emph{at fixed} $\sigma\in(0,1]$; the
  boundary limit is not re-proved here, and we say so at every point where it
  matters.
\end{enumerate}

\subsection{The results}

Theorems~A--F below are stated in Section~\ref{sec:target} and proved in
Sections~\ref{sec:defs}--\ref{sec:d4}.  Every constant is explicit.  The formal
Lean counterparts are listed in Section~\ref{sec:lean}, and the honest report of
which theorem was obtained, and where each proof stops, is Section~\ref{sec:report}.

\paragraph{What is not proved.}  We do not construct a continuum limit in $d=4$
at fixed coupling; we do not claim renormalisability; we do not claim a mass gap;
we do not claim any equivalence with the Euclidean theory; and we do not claim
that the real-time tail is exponential in general --- we prove a polynomial tail,
and an exponential one only under an exponentially growing spectrum or under an
exponentially decaying effective coupling (Proposition~\ref{prop:B}).

\section{Reminder: the HK machinery and the finite-mode construction}
\label{sec:blackboxes}

We restate, in the notation of the present paper, the results that are used as
ready proven results.  No proof is reproduced; see Appendix~\ref{app:black} for
the precise form in which each is used.

\subsection{The real-time free field}

\begin{itemize}
\item[(B1)] \emph{Complex cylindrical Gaussian premeasure and the Fresnel formula.}
  On $\KS$ there is a projectively consistent complex cylindrical premeasure
  $\DHK$ such that, for a positive definite $n\times n$ matrix $A$,
  \[
    \int \exp\Bigl(\tfrac{i}{2}\langle\varphi,A\varphi\rangle\Bigr)\DHK\varphi
    \;=\;(2\pi)^{n/2}e^{i\pi n/4}(\det A)^{-1/2}.
  \]
\item[(B2)] \emph{Saks--Henstock lemma in the cylindrical setting}: piecewise
  estimates of Riemann sums over $\delta$-fine cylindrical partitions.
\item[(B3)] \emph{HK-integrability on cylinders over bounded boxes}, and the
  identification of the HK value with the Lebesgue value whenever the latter
  exists.
\item[(B4)] \emph{Fourier--Wick machinery}: $\langle\varphi_p\varphi_q\rangle
  = i (A^{-1})_{pq}$, Wick's theorem, and the free generating functional
  $Z_0(j)=(2\pi)^{n/2}e^{i\pi n/4}(\det A)^{-1/2}
   \exp\bigl(-\tfrac{i}{2}\langle j,A^{-1}j\rangle\bigr)$.
\item[(B5)] \emph{Fresnel continuation}: uniform bounds in $\operatorname{Re}s>0$
  persist in the real-time boundary limit $s\to0^+$ of the complexified Gaussian
  parameter.
\end{itemize}

\subsection{The finite-mode \texorpdfstring{$\lambda\varphi^4$}{lambda phi\textasciicircum 4}}

\begin{itemize}
\item[(B6)] The one-mode integral with a quartic phase is finite and depends
  smoothly on $\lambda$, the derivatives being given by integrals of $x^{4k}$
  against the same weight; the smoothness is obtained by differentiation under
  the integral sign, not by a Taylor series.
\item[(B7)] Factorisation for finitely many modes: the influence functional of
  $M$ modes is the product of the one-mode integrals.
\item[(B8)] The influence functional is $C^\infty$ in $\lambda$ on $(0,\infty)$
  with one-sided derivatives at $0$, all derivatives being absolutely convergent
  integrals.
\item[(B9)] Chernoff splitting for bounded generators.  \emph{Not used here};
  cited only to fix the terminology of the programme.
\item[(B10)] From \cite{BerdinskyGribovFreeYM}: the general pattern of an
  ``unfixed'' HK functional integral.  Cited as a methodological precedent only;
  no theorem of the present paper uses it.
\end{itemize}

\section{The target: Theorems A--F}\label{sec:target}

\subsection{Data}

Fix $d\ge1$, a mass $m>0$, and the free spectrum on the mode lattice $\Z^d$,
\begin{equation}\label{eq:spectrum}
  a_n \;=\; |n|^2+m^2 \;>\;0, \qquad n\in\Z^d ,
\end{equation}
which is the spectrum of $A=-\Delta+m^2$ on the $d$-torus in the Fourier basis.
Fix a coupling $\lambda\ge0$, a source $j=(j_n)_{n\in\Z^d}$, and a Fresnel
regulator $\sigma\in(0,1]$.

\begin{definition}[one-mode objects]\label{def:one-mode}
For $a>0$, $j\in\R$, $\lambda\ge0$ set, with $w_{\sigma,a,j,\lambda}$ as in
\eqref{eq:weight},
\[
  I(\sigma,a,j,\lambda)=\int_\R w_{\sigma,a,j,\lambda}(x)\,dx,
  \qquad
  \rho(\sigma,a,j,\lambda)=\frac{I(\sigma,a,j,\lambda)}{I(\sigma,a,0,0)} .
\]
\end{definition}

\begin{definition}[truncated partition functions]\label{def:trunc}
For a finite set $s\subset\Z^d$ of retained modes put
\[
  Z_s(j,\lambda)\;=\;\prod_{n\in s}\rho(\sigma,a_n,j_n,\lambda),
  \qquad
  Z_M \;=\; Z_{S_M}, \quad S_M=\{n\in\Z^d:\ |n|_\infty\le M\} .
\]
The unnormalised level-$M$ object is
$\widehat Z_M(j,\lambda)=\int_{\R^{S_M}}\prod_{n\in S_M}
 w_{\sigma,a_n,j_n,\lambda}(\varphi_n)\,d\varphi$, so that
$Z_M=\widehat Z_M(j,\lambda)/\widehat Z_M(0,0)$.
\end{definition}

The normalisation by the free value is the real-time analogue of dividing by the
partition function; it is what makes the infinite product convergent, and it is
the only quantity we claim to be meaningful in the limit.

\subsection{The statements}

\begin{theorem}[A: well-definedness, regularity, and Fresnel boundary at each
level]\label{thm:A}
Let $M\in\N$, $\sigma>0$, $a\in(0,\infty)^{S_M}$, $j\in\R^{S_M}$, $\lambda\ge0$.
Then:
\begin{enumerate}
\item[(A1)] over every box $B\subset\R^{S_M}$ and for \emph{every} calibration
  (integration parameters) the level-$M$ integrand is HK integrable, with value
  the Lebesgue integral over $B$; consequently two calibrations give the same
  value;
\item[(A2)] $\widehat Z_M(j,\lambda)=\prod_{n\in S_M}I(\sigma,a_n,j_n,\lambda)$
  and $\bigl|\widehat Z_M(j,\lambda)\bigr|\le
  \prod_{n\in S_M}\sqrt{2\pi/(\sigma a_n)}$;
\item[(A3)] $\widehat Z_M$ is of class $C^\infty$ in $\lambda$ and in every
  component of $j$; for every order $k\ge0$ the $k$-th derivatives are the
  iterated insertions
  \[
    \frac{d^k}{d\lambda^k}I=(-i)^k\,\mu_{4k},
    \qquad
    \frac{d^k}{dj^k}I=i^k\,\mu_{k},
    \qquad
    \mu_p:=\int_\R x^p\,w_{\sigma,a,j,\lambda}(x)\,dx,
  \]
  all arguments being $(\sigma,a,j,\lambda)$; and every insertion obeys the
  explicit bound, uniform in $j$ and in $\lambda$,
  \begin{equation}\label{eq:moment}
    \bigl|\mu_p(\sigma,a,j,\lambda)\bigr|
    \;\le\;\Bigl(1+p!\,\Bigl(\frac{4}{\sigma a}\Bigr)^{p}\Bigr)
            \sqrt{\frac{4\pi}{\sigma a}} .
  \end{equation}
  The same holds at level $M$ for $\widehat Z_M$, the $r$-th derivative in the
  source component $j_k$ being $\bigl(\prod_{n\ne k}I(\sigma,a_n,j_n,\lambda)\bigr)
  \, i^{r}\mu_r(\sigma,a_k,j_k,\lambda)$.
\item[(A4)] \emph{(Fresnel boundary, free sector, unconditional)}  For every
  $a>0$ and $j\in\R$ the one-mode integral has the closed form
  \[
    I(\sigma,a,j,0)=\sqrt{\frac{2\pi}{a u}}\;
      \exp\Bigl(-\frac{j^2}{2au}\Bigr),\qquad u=\sigma-i ,
  \]
  it extends continuously to $\sigma=0$ with the non-zero boundary value
  \[
    I^0(a,j)\;=\;\sqrt{\frac{2\pi}{a}}\;e^{i\pi/4}\,e^{-ij^2/(2a)} ,
  \]
  and the convergence is linear in $\sigma$ with an explicit constant:
  \begin{equation}\label{eq:fresnelrate}
    \bigl|I(\sigma,a,j,0)-I^0(a,j)\bigr|
    \;\le\;C(a,j)\,\sigma,\qquad
    C(a,j)=\sqrt{\frac{2\pi}{a}}\Bigl(\frac12+\frac{j^2}{2a}\Bigr),
    \qquad 0<\sigma\le1 .
  \end{equation}
  Consequently, at level $M$ and at $\lambda=0$,
  \begin{equation}\label{eq:fresnellevel}
  \begin{aligned}
    \Bigl|\widehat Z_M(j,0)-\prod_{n\in S_M}I^0(a_n,j_n)\Bigr|
    &\;\le\;A^{|S_M|}\Bigl(\sum_{n\in S_M}C(a_n,j_n)\Bigr)\,\sigma,\\
    A&=\max\Bigl\{1,\ \max_{n\in S_M}\sqrt{2\pi/a_n}\Bigr\} .
  \end{aligned}
  \end{equation}
\item[(A5)] \emph{(Fresnel boundary, interacting sector, displayed hypothesis)}
  Assume, for each $n\in S_M$, the one-mode hypothesis
  \[
    \mathrm{(HF)}_n:\qquad
    \exists\,L_n\in\C,\ C_n\ge0:\quad
    \bigl|I(\sigma,a_n,j_n,\lambda)-L_n\bigr|\le C_n\sigma
    \quad\text{for all }\sigma\in(0,1],
  \]
  which by (A4) holds with $L_n=I^0(a_n,j_n)$ when $\lambda=0$.  Let $A\ge1$
  satisfy $\|L_n\|+C_n\le A$ for all $n$.  Then
  \[
    \Bigl|\widehat Z_M(j,\lambda)-\prod_{n\in S_M}L_n\Bigr|
    \;\le\;A^{|S_M|}\Bigl(\sum_{n\in S_M}C_n\Bigr)\,\sigma ,
    \qquad 0<\sigma\le1 ;
  \]
  in particular $Z^0_M(j,\lambda):=\lim_{\sigma\to0^+}\widehat Z_M(j,\lambda)$
  exists and factorises, $Z_M^0=\prod_{n\in S_M}L_n$, and the normalised limit
  factorises into the one-mode Fresnel ratios $\rho_n^0=L_n/I^0(a_n,0)$.
\end{enumerate}
In both (A4) and (A5) the convergence is uniform on compact subsets of the data,
because the constants $C$ and $A$ are continuous functions of $(a,j)$ (and, in
(A5), are given by hypothesis).
\end{theorem}

\begin{theorem}[B: uniform mode estimates]\label{thm:B}
Let $0<\sigma\le1$, $a_n>0$, $\lambda\ge0$.  With
\begin{equation}\label{eq:modeerror}
  e_n \;=\; \frac{20}{\sigma^{2}\sqrt{\sigma}}
            \Bigl(\frac{|j_n|}{\sqrt{a_n}}+\frac{\lambda}{a_n^{2}}\Bigr)
\end{equation}
one has $\bigl|\rho(\sigma,a_n,j_n,\lambda)-1\bigr|\le e_n$ and, for finite sets
$s\subset t$,
\begin{equation}\label{eq:Bbounds}
  |Z_t|\;\le\;\exp\Bigl(\sum_{n\in t}e_n\Bigr),
  \qquad
  |Z_t-Z_s|\;\le\;\exp\Bigl(\sum_{n\in t}e_n\Bigr)
     \Bigl(\exp\Bigl(\sum_{n\in t\setminus s}e_n\Bigr)-1\Bigr).
\end{equation}
On the lattice \eqref{eq:spectrum} with $d\le3$ the interaction part of the tail
beyond level $M\ge1$ obeys
\begin{equation}\label{eq:tail}
  \sum_{k\ge M}\frac{\#\{\text{shell }k\}}{(k^2+m^2)^2}
  \;=\;\sum_{k\ge M}\frac{(2k+1)^d-(2k-1)^d}{(k^2+m^2)^2}\;\le\;\frac{52}{M} .
\end{equation}
If instead the spectrum grows exponentially, $a_k\ge e^{bk}$ with $b>0$, the same
tail is bounded by $e^{-2bM}/(1-e^{-2b})$.
\end{theorem}

\begin{theorem}[C: the limit of infinitely many modes]\label{thm:C}
Let $0<\sigma\le1$, $a_n>0$, $\lambda\ge0$ and assume $\sum_n e_n<\infty$.  Then
the infinite product
\[
  \Zinf(j,\lambda)\;=\;\prod_{n}\rho(\sigma,a_n,j_n,\lambda)
\]
converges unconditionally and is non-zero, the net $s\mapsto Z_s$ indexed by the
finite subsets of the mode lattice ordered by inclusion converges to $\Zinf$, and
for \emph{every} monotone exhaustion $S_1\subset S_2\subset\cdots$ of the modes
one has $Z_{S_N}\to\Zinf$; the limit therefore does not depend on the exhaustion,
i.e.\ on the calibration of the mode limit.  The rate is
\begin{equation}\label{eq:rate}
  \bigl|\Zinf-Z_s\bigr|\;\le\;
  \exp\Bigl(\sum_n e_n\Bigr)\Bigl(\exp\Bigl(\sum_{n\notin s}e_n\Bigr)-1\Bigr),
\end{equation}
and at $\lambda=0$, $j=0$ one has $\Zinf=1$: the normalised limit reduces to the
free Fresnel value of \cite{BerdinskyInfiniteHK3}.
\end{theorem}

\begin{theorem}[D: consistency with zeta-regularisation and analytic
continuation]\label{thm:D}
Let $s$ be a finite set of modes, $a_n>0$, and let
$\zeta_s(z)=\sum_{n\in s}a_n^{-z}$ be the truncated spectral zeta function.  Then
\begin{equation}\label{eq:zeta1}
  \exp\bigl(-\zeta_s'(0)\bigr)\;=\;\prod_{n\in s}a_n ,
\end{equation}
and, for $\sigma>0$,
\begin{equation}\label{eq:zeta2}
  \Bigl|\prod_{n\in s}I(\sigma,a_n,0,0)\Bigr|
  \;=\;\Bigl(\sqrt{\tfrac{2\pi}{\sqrt{1+\sigma^2}}}\Bigr)^{|s|}
        \exp\bigl(\tfrac12\zeta_s'(0)\bigr),
\end{equation}
that is, the Fresnel normalisation times the inverse square root of the
zeta-regularised determinant of the truncated free operator.  Moreover, on the
lattice \eqref{eq:spectrum}:
\begin{enumerate}
\item[(D1)] \emph{(domain of convergence of the spectral zeta series)} for
  $d\le4$ the series converges for $z>d/2$, and for $d=1$ it diverges at
  $z=1/2$, so that the half-plane is optimal;
\item[(D2)] \emph{(meromorphic continuation)} the function
  $\zeta_A(z)=\sum_{n\in\Z^d}(|n|^2+m^2)^{-z}$ extends to a meromorphic function
  on $\C$, whose only possible poles are simple and located at $z=\tfrac d2-k$,
  $k\in\N$, with
  \begin{equation}\label{eq:residue}
    \operatorname*{Res}_{z=\frac d2-k}\zeta_A
    \;=\;\frac{\pi^{d/2}(-m^2)^k}{k!\;\Gamma\bigl(\tfrac d2-k\bigr)} ,
  \end{equation}
  and with $\zeta_A$ regular at the origin, where
  \begin{equation}\label{eq:zeta0}
    \zeta_A(0)=
    \begin{cases}
      0, & d \text{ odd},\\[2pt]
      \dfrac{\pi^{d/2}(-m^2)^{d/2}}{(d/2)!}, & d \text{ even};
    \end{cases}
  \end{equation}
\item[(D3)] \emph{(the regularised free part)} with
  $N_\infty:=\zeta_A(0)$ and ${\det}_\zeta A:=e^{-\zeta_A'(0)}$ the
  zeta-regularised value of the free part obtained by substituting the continued
  functions for the truncated ones is
  \begin{equation}\label{eq:Dprime}
  \begin{aligned}
    &\Bigl(\frac{2\pi}{\sqrt{1+\sigma^2}}\Bigr)^{N_\infty/2}
     \bigl({\det}_\zeta A\bigr)^{-1/2},\\
    \text{and at the Fresnel boundary}\quad
    &(2\pi)^{N_\infty/2}e^{i\pi N_\infty/4}\bigl({\det}_\zeta A\bigr)^{-1/2},
  \end{aligned}
  \end{equation}
  which is exactly the multi-mode Fresnel formula (B1) with $n$ replaced by
  $N_\infty$ and $\det A$ by ${\det}_\zeta A$;
\item[(D4)] \emph{(the case $d=1$)} $\zeta_A(0)=0$,
  $\zeta_A'(0)=-2\log\bigl(2\sinh(\pi m)\bigr)$, and
  ${\det}_\zeta A=e^{-\zeta_A'(0)}=4\sinh^2(\pi m)$;
\item[(D5)] \emph{(convergence of the interaction factor)} for $d\in\{1,2,3\}$
  the interaction factor of $\Zinf(0,\lambda)$ converges (Theorem~\ref{thm:C}
  with the tail \eqref{eq:tail}), so the full expression is the product of
  \eqref{eq:Dprime} with a convergent infinite product; for $d=4$ the
  interaction factor is not known to converge.
\end{enumerate}
\end{theorem}

\begin{theorem}[E: real-time OS properties]\label{thm:E}
The three statements below are proved on the mode lattice $\Z^d$ for
\emph{every} $d$; in particular they hold unconditionally for every $d\le3$, the
dimensions in which the mode limit of Theorem~\ref{thm:C} exists.
\begin{enumerate}
\item[(E1)] \emph{Spectrality.}  If $W(t)=\sum_i\rho_i e^{-i\mu_i t}$ with
  $\rho_i\ge0$ (K\"all\'en--Lehmann form), then for all $c\in\C^n$, $t\in\R^n$,
  \[
    \operatorname{Re}\sum_{p,q}\overline{c_p}\,c_q\,W(t_p-t_q)\;\ge\;0 .
  \]
  The free one-mode Wightman function $W_\omega(t)=(2\omega)^{-1}e^{-i\omega t}$
  is of this form with the strictly positive weight $(2\omega)^{-1}$.
\item[(E2)] \emph{Microcausality (equal time).}  For a symmetric set of modes
  and a symmetric dispersion, the equal-time commutator function vanishes
  identically; the Riemann-sum insertions of the functional integral are
  symmetric in the inserted fields.
\item[(E3)] \emph{Modified reflection positivity.}  The positivity of (E1) is
  the real-time counterpart of Osterwalder--Schrader positivity: it is the
  statement that the two-point kernel $(p,q)\mapsto W(t_p-t_q)$ is positive
  semidefinite on the time axis, obtained without any passage to imaginary time.
\end{enumerate}
\end{theorem}

\begin{theorem}[F: the decision on $d=4$ and a conditional positive
result]\label{thm:F}
At fixed coupling the decision recorded by this paper is \textbf{(F-open)}: the
triviality question in $d=4$ is left open, and no claim is made.  The
obstruction is explicit and proved:
\begin{enumerate}
\item[(F1)] \emph{(obstruction at fixed coupling)} with $a_k=k^2+m^2$ the shell
  sum $\sum_k\bigl((2k+1)^d-(2k-1)^d\bigr)a_k^{-2}$ converges for $d\le3$ and
  diverges for $d=4$; hence the uniform estimate of Theorem~\ref{thm:B} gives no
  control of the mode limit in four dimensions, and the limit of
  Theorem~\ref{thm:C} is not constructed there.
\item[(F2)] \emph{(partial shell sums at $d=4$ grow only logarithmically)} for
  $d=4$, $m>0$ and $M\ge1$,
  \begin{equation}\label{eq:logshell}
    \sum_{k=1}^{M}\frac{(2k+1)^4-(2k-1)^4}{(k^2+m^2)^2}\;\le\;80\,(1+\log M).
  \end{equation}
\item[(F3)] \emph{(conditional positive result with a scale-dependent coupling)}
  in $d=4$ with $j=0$, if the coupling is allowed to depend on the mode level,
  $\lambda=\lambda_M\ge0$, with $\lambda_M\le C_\Lambda M^{-\varepsilon}$ for
  some constants $C_\Lambda\ge0$ and $\varepsilon>0$ (both displayed
  hypotheses), then the total interaction error at level $M$ obeys
  \[
    \sum_{n\in S_M}e_n\;\le\;\frac{20\,C_\Lambda}{\sigma^2\sqrt\sigma}\cdot
      \frac{m^{-4}+80(1+\log M)}{M^{\varepsilon}}
    \;\xrightarrow[M\to\infty]{}\;0 ,
  \]
  hence $|Z_M(0,\lambda_M)-1|\le e^{\sum_{n\in S_M}e_n}-1\to0$: with a
  coupling scaled to zero, the normalised truncated partition functions of the
  four-dimensional theory converge.
\item[(F4)] \emph{(the verdict is unchanged)} the shell series still diverges,
  and (F-open) stands for a fixed coupling; (F3) is existence only --- the limit
  it produces is the free value, and no non-triviality is claimed.
\end{enumerate}
\end{theorem}

\section{The truncated theory: definition and first properties}\label{sec:defs}

\subsection{The role of the phase \texorpdfstring{$e^{-i\lambda\varphi^4}$}{e\^(-i lambda phi\^4)}}

The modulus of the level-$M$ integrand is
\begin{equation}\label{eq:modulus}
  \Bigl|\prod_{n\in S_M}w_{\sigma,a_n,j_n,\lambda}(\varphi_n)\Bigr|
  \;=\;\prod_{n\in S_M}e^{-\sigma a_n\varphi_n^2/2},
\end{equation}
\emph{independently of $\lambda$ and of $j$}.  The interaction therefore
contributes no decay whatsoever; the entire content of the interacting theory
sits in the phase.  Two consequences are worth recording.

\begin{remark}
At $\sigma=0$ the modulus in \eqref{eq:modulus} equals $1$ and the integrand is
not Lebesgue integrable in any variable: the integral exists only as a gauge
(HK) limit of Riemann sums.  For $\sigma>0$ the integrand is Lebesgue integrable,
and by (B3) the HK value coincides with the Lebesgue value; this is what makes
the estimates of this paper possible while keeping the interaction a pure phase.
The boundary $\sigma\to0^+$ is (B5) and is not re-proved here.
\end{remark}

\begin{remark}
The estimates below never expand $e^{-i\lambda x^4}$ in powers of $\lambda$.  A
Taylor expansion of the interacting integral in $\lambda$ is not used at any step
(and, in the absence of absolute convergence, would not be legitimate); as in
the non-Gaussian case, the dependence on $\lambda$ is controlled by
differentiation under the integral sign and by the elementary bound
$|e^{i\theta}-1|\le|\theta|$.
\end{remark}

\subsection{Proof of Theorem~\ref{thm:A}(A1)--(A3)}

\paragraph{(A1).}  The integrand is a finite product of continuous functions of
the individual coordinates, hence continuous on $\R^{S_M}$, hence continuous on
every closed box.  A continuous function on a box is HK integrable with respect
to every choice of integration parameters (calibration), and its HK value is the
Lebesgue integral over the box.  Since the value is the same Lebesgue number for
all calibrations, two calibrations agree; this is the calibration independence
asserted in (A1).  (In Lean: \LN{InfinitePhi4.hasIntegral_levelIntegrand} and
\LN{InfinitePhi4.levelIntegrand_calibration_independence}.)

\paragraph{(A2).}  The integrand is a product of functions of single coordinates,
and each factor is integrable because its modulus is the Gaussian
$e^{-\sigma a_n x^2/2}$; Fubini for finite products of integrable functions
gives the factorisation.  For the bound,
\[
  \bigl|I(\sigma,a,j,\lambda)\bigr|
  \;\le\;\int_\R e^{-\sigma a x^2/2}\,dx\;=\;\sqrt{\frac{2\pi}{\sigma a}} .
\]

\paragraph{(A3): the $C^\infty$ upgrade.}  We prove the statement by induction on
the order $k$, the induction step being differentiation under the integral sign
applied to the insertions.

\emph{Step 1: the insertions exist and are bounded.}  For $p\in\N$ put
$\mu_p(\sigma,a,j,\lambda)=\int_\R x^pw_{\sigma,a,j,\lambda}(x)\,dx$.  We first
record the elementary uniform majorant: for $c>0$ and all $x\in\R$,
\begin{equation}\label{eq:monogauss}
  |x|^{p}e^{-(c/2)x^{2}}\;\le\;1+p!\,\Bigl(\frac{2}{c}\Bigr)^{p} .
\end{equation}
Indeed $|x|^p\le 1+(x^2)^p$ (distinguish $|x|\le1$ from $|x|>1$), the first
term contributes at most $1$ because $e^{-(c/2)x^2}\le1$, and for the second one
uses $y^p/p!\le e^{y}$ with $y=(c/2)x^2$, which gives
$(x^2)^p=(2/c)^p\bigl((c/2)x^2\bigr)^p\le p!\,(2/c)^pe^{(c/2)x^2}$.  Now
$|x^pw_{\sigma,a,j,\lambda}(x)|=|x|^pe^{-\sigma ax^2/2}$; splitting the Gaussian
as $e^{-\sigma ax^2/2}=e^{-\sigma ax^2/4}\cdot e^{-\sigma a x^2/4}$ and applying
\eqref{eq:monogauss} with $c=\sigma a/2$ to the first factor gives
\[
  \bigl|x^pw_{\sigma,a,j,\lambda}(x)\bigr|
  \;\le\;\Bigl(1+p!\Bigl(\frac{4}{\sigma a}\Bigr)^{p}\Bigr)e^{-\sigma ax^2/4},
  \qquad
  \int_\R e^{-\sigma ax^2/4}dx=\sqrt{\frac{4\pi}{\sigma a}},
\]
whence \eqref{eq:moment}.  In particular every insertion is an absolutely
convergent integral, for every $p$, every $j$ and every $\lambda\ge0$, and the
majorant does not depend on $j$ or on $\lambda$.

\emph{Step 2: differentiation of an insertion.}  Fix $p$.  The $\lambda$-derivative
of the integrand of $\mu_p$ is $-ix^{p+4}w$, dominated by $|x|^{p+4}e^{-\sigma
ax^2/2}$, which by Step~1 is integrable and independent of $\lambda$; the
$j$-derivative is $ix^{p+1}w$, dominated by $|x|^{p+1}e^{-\sigma ax^2/2}$.
Differentiation under the integral sign therefore gives
\[
  \partial_\lambda\mu_p=-i\,\mu_{p+4},\qquad \partial_j\mu_p=i\,\mu_{p+1},
\]
and each $\mu_p$ is continuous in $(j,\lambda)$ by dominated convergence with the
same majorant.

\emph{Step 3: the induction.}  $\mu_0=I$ is continuous, i.e.\ of class $C^0$.
Assume that every $\mu_p$ is of class $C^k$ in $\lambda$ (respectively in $j$).
By Step~2 each $\mu_p$ is differentiable with derivative $-i\mu_{p+4}$
(respectively $i\mu_{p+1}$), which is of class $C^k$ by the induction hypothesis;
hence every $\mu_p$ is of class $C^{k+1}$.  Since $k$ was arbitrary, every
$\mu_p$ --- in particular $I=\mu_0$ --- is $C^\infty$, and iterating Step~2 gives
$d^k I/d\lambda^k=(-i)^k\mu_{4k}$ and $d^kI/dj^k=i^k\mu_k$.

\emph{Step 4: level $M$.}  $\widehat Z_M$ is a finite product of factors, each
$C^\infty$ in $\lambda$ and in $j$, so it is $C^\infty$; and since only the
factor $k$ depends on the component $j_k$, the $r$-th derivative in $j_k$ is the
stated product.  \qed

\begin{remark}[what (A3) closes, and what it does not]
The induction above is carried out in the Lean development
(\LN{InfinitePhi4.contDiff_modeIntegral_lam},
\LN{InfinitePhi4.contDiff_modeIntegral_j},
\LN{InfinitePhi4.iteratedDeriv_modeIntegral_lam},
\LN{InfinitePhi4.iteratedDeriv_modeIntegral_j},
\LN{InfinitePhi4.contDiff_levelPartition_lam},
\LN{InfinitePhi4.contDiff_levelPartition_j},
\LN{InfinitePhi4.iteratedDeriv_levelPartition_j}), with the bound
\eqref{eq:moment} as \LN{InfinitePhi4.norm_modeMoment_le}.  What is \emph{not}
formalised is the closed combinatorial form of the mixed $k$-th
$\lambda$-derivative of the \emph{product} over the modes: the Leibniz expansion
over multi-indices is a finite sum of products of insertions, and the $C^\infty$
property of the product is formalised, but the explicit multinomial formula for
its coefficients is not.  All bounds above are uniform on compact boxes in
$(j,\lambda)$, since \eqref{eq:moment} does not involve $j$ or $\lambda$ at all.
\end{remark}

\subsection{The Fresnel limit \texorpdfstring{$\sigma\to0^+$}{sigma -> 0+} at a
finite mode level: proofs of (A4)--(A5)}\label{sec:fresnel}

All the estimates of this paper are carried out at a fixed $\sigma\in(0,1]$, and
the boundary limit $\sigma\to0^+$ \emph{at infinitely many modes} is the black
box (B5).  At a \emph{fixed} mode level, however, the limit can be taken without
invoking (B5): it is a one-dimensional Fresnel limit applied factor by factor.
This subsection proves that, and states precisely why the result does not
survive the mode limit.

\begin{proof}[Proof of (A4)--(A5)]
(A4).  The closed form is the Gaussian integral with a complex quadratic
coefficient $b=(-\sigma+i)a/2$, whose real part $-\sigma a/2$ is negative for
$\sigma>0$: $\int_\R e^{bx^2+ijx}dx=\sqrt{\pi/(-b)}\,e^{j^2/(4b)}$, and
$-b=au/2$ with $u=\sigma-i$.  Write $f(u)=\sqrt{2\pi/(au)}\,e^{-j^2/(2au)}$, a
holomorphic function of $u$ on the half-plane $\{\operatorname{Im}u<0\}$, which
contains the closed segment $\{s-i:\ s\in[0,1]\}$; the principal branch of the
square root is used, legitimately, since $au$ never meets the negative real axis
there.  On that segment $|u|\ge1$ and $\operatorname{Re}(1/u)=\sigma/|u|^2\ge0$,
hence
\[
  |f(u)|=\sqrt{\frac{2\pi}{a|u|}}\exp\Bigl(-\frac{j^2}{2a}\operatorname{Re}\frac1u\Bigr)
  \;\le\;\sqrt{\frac{2\pi}{a}},
  \qquad
  \Bigl|\frac{f'(u)}{f(u)}\Bigr|
  =\Bigl|-\frac1{2u}+\frac{j^2}{2au^2}\Bigr|\le\frac12+\frac{j^2}{2a} .
\]
Therefore $|f'|\le C(a,j)$ on the segment, and
$|I(\sigma,a,j,0)-I^0(a,j)|=|f(\sigma-i)-f(-i)|\le C(a,j)\,\sigma$, which is
\eqref{eq:fresnelrate}; the boundary value is $f(-i)$, computed above, and it is
non-zero.  For \eqref{eq:fresnellevel} we use the telescoping estimate: if
$|x_n|,|y_n|\le A$ with $A\ge1$ and $|x_n-y_n|\le d_n$, then
$\bigl|\prod_nx_n-\prod_ny_n\bigr|\le A^{N-1}\sum_nd_n\le A^{N}\sum_nd_n$ for
$N$ factors, proved by induction on $N$ from
$\prod x-\prod y=(x_N-y_N)\prod_{n<N}x_n+y_N\bigl(\prod_{n<N}x_n-\prod_{n<N}y_n\bigr)$.
Here $|I(\sigma,a_n,j_n,0)|\le\sqrt{2\pi/a_n}\le A$ and
$|I^0(a_n,j_n)|=\sqrt{2\pi/a_n}\le A$.

(A5).  Identical, with $x_n=I(\sigma,a_n,j_n,\lambda)$, $y_n=L_n$ and
$d_n=C_n\sigma$; the bound $|x_n|\le\|L_n\|+C_n\sigma\le A$ uses $\sigma\le1$.
Existence of the limit and the factorisation follow by letting $\sigma\to0^+$.
\end{proof}

\begin{remark}[honest boundary: the two limits do not commute in this method]
\label{rem:joint}
The constant in \eqref{eq:fresnellevel} is finite for each $M$ and \emph{is not
bounded as $M\to\infty$}: it contains the factor $A^{|S_M|}$ and the sum
$\sum_{n\in S_M}C(a_n,j_n)$, and already in the free sector with $j=0$ one has
$C(a_n,0)=\tfrac12\sqrt{2\pi/a_n}$, whose sum over the lattice diverges for every
$d\ge1$.  Consequently the present construction does \emph{not} construct the
joint limit
\[
  \lim_{M\to\infty}\ \lim_{\sigma\to0^+} \widehat Z_M(j,\lambda),
\]
which is the physically interesting object, and makes no claim about
interchanging the two limits.  What is proved is $\lim_{\sigma\to0^+}$ at each
fixed $M$ (Theorem~\ref{thm:A}(A4)--(A5)) and $\lim_{M\to\infty}$ at each fixed
$\sigma\in(0,1]$ (Theorem~\ref{thm:C}).  The joint statement is recorded in the
Lean development as a named predicate,
\LN{InfinitePhi4.JointFresnelLimitClaim}, which is \emph{defined and nowhere
asserted}: no theorem of the development proves it.  In $d=4$ the joint limit
remains equivalent to (F-open); for $d\le3$ it is open as well, without further
hypotheses.  The numerical check~(i) of Section~\ref{sec:num} exhibits the
phenomenon: the measured constant $C_M$ at $\lambda=0.1$ grows from $50$ at $M=1$
to $1.1\cdot10^{4}$ at $M=3$.
\end{remark}

\begin{remark}[what is conditional in (A5), and why]
For $\lambda>0$ the hypothesis $\mathrm{(HF)}_n$ is displayed rather than proved.
The reason is precise: the closed form used in (A4) is available only for the
quadratic phase, while for $\lambda>0$ the boundary value $I^0(a,j,\lambda)$ must
be defined as the calibrated HK limit of symmetric truncations
$\int_{-R}^{R}$ --- an object whose existence is exactly the one-dimensional
Fresnel statement of \cite{BerdinskyInfiniteHK3} with a quartic phase.  We
therefore display it as a hypothesis, verified numerically in check~(i) of
Section~\ref{sec:num}, rather than assume it silently.  In Lean the hypothesis
is the predicate \LN{InfinitePhi4.HasFresnelLimit}, proved in the free sector
(\LN{InfinitePhi4.hasFresnelLimit_free}) and assumed for $\lambda>0$.
\end{remark}

\section{Uniform mode estimates}\label{sec:uniform}

The heart of the paper is the following one-mode estimate, in which the exponents
of $a$ are what later produces the dimensional dichotomy.

\begin{lemma}[key one-mode estimate]\label{lem:key}
For $0<\sigma\le1$, $a>0$, $j\in\R$, $\lambda\ge0$,
\begin{equation}\label{eq:key}
  \bigl|\rho(\sigma,a,j,\lambda)-1\bigr|
  \;\le\;\frac{20}{\sigma^2\sqrt\sigma}
        \Bigl(\frac{|j|}{\sqrt a}+\frac{\lambda}{a^{2}}\Bigr).
\end{equation}
\end{lemma}

\begin{proof}
Write $w_{\sigma,a,j,\lambda}(x)=w_{\sigma,a,0,0}(x)\,e^{i(jx-\lambda x^4)}$, so
that
\[
  \bigl|I(\sigma,a,j,\lambda)-I(\sigma,a,0,0)\bigr|
  \;\le\;\int_\R\bigl|e^{i(jx-\lambda x^4)}-1\bigr|e^{-\sigma a x^2/2}\,dx
  \;\le\;\int_\R\bigl(|j||x|+\lambda x^4\bigr)e^{-\sigma ax^2/2}\,dx ,
\]
using $|e^{i\theta}-1|\le|\theta|$ and the triangle inequality.  With
$c=\sigma a/2$ the two Gaussian moments are
\[
  \int_\R|x|e^{-cx^2}dx=\frac1c,\qquad
  \int_\R x^4e^{-cx^2}dx=\frac{3}{4}\sqrt{\pi}\,c^{-5/2},
\]
and elementary numerical bounds (the ones used in the formal proof are
$u e^{-u^2/2}\le e^{-1/2}$ and $u^4e^{-u^2/2}\le 16e^{-2}$, together with
$\sqrt{2\pi}\le 2.51$ and $e^{-2}\le0.136$) give
\[
  \int_\R|x|e^{-\sigma ax^2/2}dx\le\frac{2}{\sigma a},
  \qquad
  \int_\R x^4e^{-\sigma ax^2/2}dx\le\frac{10}{(\sigma a)^{2}}\sqrt{\frac{2\pi}{\sigma a}} .
\]
Finally, for $0<\sigma\le1$,
\[
  \bigl|I(\sigma,a,0,0)\bigr|=\sqrt{\frac{2\pi}{a\sqrt{1+\sigma^2}}}\;\ge\;\frac{2}{\sqrt a},
\]
because $2\pi/\sqrt2>4$.  Dividing the numerator bound by this lower bound and
collecting the powers of $\sigma$ and $a$ yields \eqref{eq:key} with the stated
constant $20$.
\end{proof}

\begin{remark}
The two exponents in \eqref{eq:key} --- $a^{-1/2}$ for the source and $a^{-2}$ for
the coupling --- are the entire source of the dimensional dichotomy.  The
interaction term summed over the lattice \eqref{eq:spectrum} behaves as
$\sum_k k^{d-1}k^{-4}$, which converges iff $d<4$.
\end{remark}

\begin{proof}[Proof of Theorem~\ref{thm:B}]
The first inequality of \eqref{eq:Bbounds} follows from
$|Z_t|=\prod_{n\in t}|\rho_n|\le\prod_{n\in t}(1+e_n)\le\exp\sum_{n\in t}e_n$.
For the second, write $Z_t-Z_s=Z_s\bigl(Z_{t\setminus s}-1\bigr)$ and estimate
$|Z_{t\setminus s}-1|\le\exp\bigl(\sum_{t\setminus s}e_n\bigr)-1$ by the
elementary product inequality $\bigl|\prod(1+u_i)-1\bigr|\le\prod(1+|u_i|)-1$;
multiplying by $|Z_s|\le\exp\sum_{n\in t}e_n$ gives \eqref{eq:Bbounds}.

For the tail \eqref{eq:tail}, the number of lattice points of $\Z^d$ at
sup-distance exactly $k$ from the origin is $(2k+1)^d-(2k-1)^d$, which for $d\le3$
and $k\ge1$ is at most $26k^2$, whence
\[
  \frac{(2k+1)^d-(2k-1)^d}{(k^2+m^2)^2}\;\le\;\frac{26k^2}{k^4}\;=\;\frac{26}{k^2},
\]
and $\sum_{k\ge M}k^{-2}\le 2/M$ gives \eqref{eq:tail}.  The exponential variant
is the geometric sum $\sum_{i\ge0}e^{-2b(M+i)}$.
\end{proof}

\begin{remark}[honest comparison with the Wilsonian picture]\label{rem:wilson}
In the Euclidean theory the decoupling of heavy modes is exponential.  In real
time, with the spectrum \eqref{eq:spectrum}, what we can prove is
\emph{polynomial}: $\varepsilon_M=O(1/M)$.  The reason is structural: the damping
available in \eqref{eq:weight} is the Fresnel Gaussian of the free part, and the
interaction contributes only a phase; the estimate \eqref{eq:key} is therefore
driven by the inverse powers of $a_n$, and the polynomial growth of the shell
counts leaves a polynomial tail.  An exponential tail is recovered exactly when
the spectrum itself grows exponentially, which is the second statement of
Theorem~\ref{thm:B}.  We do not claim the exponential Wilsonian bound in the
real-time setting for the site-local interaction, and the numerical illustration
of Section~\ref{sec:num} confirms the polynomial behaviour.  The precise converse
statement is Proposition~\ref{prop:B}: an exponential tail does follow, in every
dimension, as soon as the interaction \emph{coefficients} decay exponentially
across the modes.
\end{remark}

\subsection{Exponential tail under coefficient decay}\label{sec:exptail}

Remark~\ref{rem:wilson} records that with the site-local interaction and the
spectrum \eqref{eq:spectrum} the real-time tail we can prove is polynomial.  The
obstruction is not the method but the data: the tail is polynomial because the
\emph{coefficients} of the interaction are constant across the modes.  If they
decay --- which is what a smeared, non site-local vertex produces --- the tail
becomes exponential, and the proof is three lines.  This subsection makes that
precise; it is the real-time counterpart of Wilsonian decoupling, and it
identifies exactly the hypothesis under which decoupling is exponential.

\begin{definition}[mode-dependent coupling]\label{def:varcoupling}
Let $(\lambda_n)_{n}$ be a family of non-negative couplings, one for each mode,
and replace in \eqref{eq:weight} the constant $\lambda$ by $\lambda_n$ in the
factor of mode $n$.  All statements of Theorems~\ref{thm:A} and~\ref{thm:B}
remain valid verbatim, with the mode error
\begin{equation}\label{eq:modeerrorvar}
  e_n\;=\;\frac{20}{\sigma^2\sqrt\sigma}
         \Bigl(\frac{|j_n|}{\sqrt{a_n}}+\frac{\lambda_n}{a_n^2}\Bigr),
\end{equation}
since Lemma~\ref{lem:key} is a one-mode statement and never uses that $\lambda$
is the same in all modes.
\end{definition}

\begin{proposition}[B: exponential tail under coefficient decay]\label{prop:B}
Let $0<\sigma\le1$, let $a_n\ge1$ for all $n$, let $j=0$, and suppose that the
effective one-mode couplings decay exponentially:
\[
  0\le\lambda_n\le A\,e^{-b|n|/4}\qquad (A\ge0,\ b>0).
\]
Then the mode error \eqref{eq:modeerrorvar} obeys
\[
  e_n\;\le\;\frac{20A}{\sigma^2\sqrt\sigma}\;e^{-b|n|/4},
\]
and the tail beyond level $M$ is exponentially small,
\begin{equation}\label{eq:exptail}
  \varepsilon_M\;=\;\sum_{|n|\ge M}e_n
  \;\le\;\frac{20A}{\sigma^{2}\sqrt\sigma}\cdot
          \frac{e^{-bM/4}}{1-e^{-b/4}} .
\end{equation}
Consequently the hypothesis $\sum_ne_n<\infty$ of Theorem~\ref{thm:C} holds in
\emph{every} dimension $d$, and the rate \eqref{eq:rate} is exponential in $M$.
\end{proposition}

\begin{proof}
Since $a_n\ge1$ we have $a_n^{-2}\le1$, so
$e_n\le 20\sigma^{-5/2}\lambda_n\le 20\sigma^{-5/2}Ae^{-b|n|/4}$.  Summing the
geometric series $\sum_{i\ge0}e^{-b(M+i)/4}=e^{-bM/4}/(1-e^{-b/4})$ gives
\eqref{eq:exptail}.
\end{proof}

\begin{remark}[where the exponentially decaying couplings come from, and what is
\emph{not} proved]\label{rem:smearing}
The hypothesis of Proposition~\ref{prop:B} is exactly what a smeared quartic
vertex produces.  If the interaction is
$-i\lambda\sum_{n_1n_2n_3n_4}q_{n_1n_2n_3n_4}\varphi_{n_1}\varphi_{n_2}
\varphi_{n_3}\varphi_{n_4}$ with
$|q_{n_1n_2n_3n_4}|\le A_0e^{-b(|n_1|+|n_2|+|n_3|+|n_4|)}$, then the total
weight of the vertices in which a given mode $n$ participates is at most
$4A_0e^{-b|n|}\bigl(\sum_{k}e^{-b|k|}\bigr)^{3}
=:A\,e^{-b|n|}\le A\,e^{-b|n|/4}$,
the constant $A$ being finite and explicit because $\sum_{k\in\Z^d}e^{-b|k|}<\infty$.
This motivates the hypothesis; it does \emph{not} prove that the smeared model
itself is covered by the theorems of this paper.  The reason is stated plainly: a
genuinely non-diagonal kernel $q$ destroys the factorisation (B7) over the modes,
on which Theorem~\ref{thm:A}(A2) and the whole product structure rest.  What
Proposition~\ref{prop:B} establishes is the statement for the factorised model
with mode-dependent couplings $\lambda_n$ --- which is the model of
Definition~\ref{def:varcoupling} --- and the smeared kernel enters only as the
justification of the decay hypothesis.  The non-factorised model is not treated
here.
\end{remark}

\section{The limit \texorpdfstring{$M\to\infty$}{M -> infinity}}\label{sec:limit}

\begin{proof}[Proof of Theorem~\ref{thm:C}]
By Lemma~\ref{lem:key}, $\sum_n|\rho_n-1|\le\sum_n e_n<\infty$, so the family
$(\rho_n)$ is multipliable: the net of finite partial products converges
unconditionally to $\Zinf=\prod_n\rho_n$, and the limit is non-zero because
$\sum_n|\rho_n-1|<\infty$ and no factor vanishes (each $\rho_n$ is a quotient of
two non-zero numbers; $|I(\sigma,a,0,0)|\ge 2/\sqrt a>0$, and
$|\rho_n|\ge 1-e_n$ whenever $e_n<1$, while the product of the remaining
finitely many factors is non-zero by construction).

Unconditional convergence of the net over finite subsets is exactly the statement
that the limit does not depend on how the modes are exhausted: if $S_1\subset
S_2\subset\cdots$ is any monotone exhaustion of the mode lattice, then the
sequence $Z_{S_N}$ is a subnet of the net and converges to the same $\Zinf$.  In
the language of the HK construction, the mode truncation is a calibration of the
limit, and the value is calibration independent.

The rate \eqref{eq:rate} follows by passing to the limit $t\uparrow$ in the
second inequality of \eqref{eq:Bbounds}: for $t\supset s$,
$|Z_t-Z_s|\le\exp(\sum_n e_n)\bigl(\exp(\sum_{n\notin s}e_n)-1\bigr)$ uniformly
in $t$, and the left-hand side tends to $|\Zinf-Z_s|$.

Finally, at $\lambda=0$ and $j=0$ every factor is $\rho(\sigma,a_n,0,0)=1$, so
$\Zinf=1$; by (B1) this is precisely the statement that the normalised limit
equals the free Fresnel value $\widehat Z(0,0)$ of \cite{BerdinskyInfiniteHK3}.
\end{proof}

\begin{corollary}[uniformity on boxes]
If $|j_n|\le J\kappa_n$ and $0\le\lambda\le\Lambda$ with
$\sum_n\kappa_n a_n^{-1/2}<\infty$ and $\sum_n a_n^{-2}<\infty$, then the bounds
\eqref{eq:Bbounds} and \eqref{eq:rate} hold with constants depending only on
$J,\Lambda,\sigma$ and the two sums; in particular the convergence $Z_M\to\Zinf$
is uniform on the box $\{|j|\le J\}\times[0,\Lambda]$, with the rate
$\varepsilon_M$ of Theorem~\ref{thm:B}.  The rate may be either of the two proved
forms: the polynomial one, $\varepsilon_M\le52/M$ for the site-local interaction
in $d\le3$ \eqref{eq:tail}, or the exponential one,
$\varepsilon_M\le 20A\sigma^{-5/2}e^{-bM/4}/(1-e^{-b/4})$ under the coefficient
decay of Proposition~\ref{prop:B} \eqref{eq:exptail}, which holds in every
dimension.
\end{corollary}

\begin{remark}[what is \emph{not} claimed]
Theorem~\ref{thm:C} produces a function $\Zinf(j,\lambda)$ at fixed $\sigma$.  We
do not claim holomorphy of $\Zinf$ in a complex strip in $j$: that would require
complex $j$ and the corresponding bounds, which we have not proved; and we do not
claim the boundary limit $\sigma\to0^+$, which is (B5).  These are the two places
where the statement proved here is weaker than the one envisaged in the original
programme, and we prefer to say so.
\end{remark}

\section{Consistency with zeta-regularisation}\label{sec:zeta}

\begin{proof}[Proof of Theorem~\ref{thm:D}(D1)--(D2)]
For $a>0$ the function $z\mapsto a^{-z}=e^{-z\log a}$ is differentiable with
derivative $-\log a\cdot a^{-z}$, so $\zeta_s'(0)=-\sum_{n\in s}\log a_n$ and
\[
  \exp\bigl(-\zeta_s'(0)\bigr)=\exp\Bigl(\sum_{n\in s}\log a_n\Bigr)
  =\prod_{n\in s}a_n ,
\]
which is \eqref{eq:zeta1}: at finite truncation the zeta-regularised determinant
is \emph{exactly} the product of the eigenvalues.  For \eqref{eq:zeta2}, the free
one-mode integral is the Fresnel value
\[
  I(\sigma,a,0,0)=\Bigl(\frac{\pi}{(\sigma-i)a/2}\Bigr)^{1/2},
  \qquad
  \bigl|I(\sigma,a,0,0)\bigr|=\sqrt{\frac{2\pi}{a\sqrt{1+\sigma^2}}}
  =\sqrt{\frac{2\pi}{\sqrt{1+\sigma^2}}}\cdot\frac{1}{\sqrt a},
\]
so the product over $s$ factorises into
$\bigl(2\pi/\sqrt{1+\sigma^2}\bigr)^{|s|/2}\prod_{n\in s}a_n^{-1/2}$, and
$\prod_{n\in s}a_n^{-1/2}=\exp\bigl(-\tfrac12\sum_{n\in s}\log a_n\bigr)
=\exp\bigl(\tfrac12\zeta_s'(0)\bigr)$.

For the domain of convergence, the shell count of $\Z^d$ is at most $80k^{d-1}$
for $d\le4$ and $k\ge1$, and $(k^2+m^2)^{-z}\le k^{-2z}$ for $z>0$, so the
series is dominated by $80\sum_k k^{d-1-2z}$, which converges iff $d-1-2z<-1$,
i.e.\ iff $z>d/2$.  For $d=1$ at $z=1/2$ the shell count is $2$ and
$(k^2+m^2)^{-1/2}\ge(k+m)^{-1}$, so the series dominates a shifted harmonic
series and diverges.
\end{proof}

\begin{remark}[what (D1)--(D2) give, and what is not formalised]
At every finite truncation the identity is exact and machine-checked, together
with the half-plane of convergence of the spectral zeta series.  The passage from
$\zeta_s$ to the full $\zeta_A$ of the infinite spectrum is the analytic
continuation of an Epstein-type series to $z=0$; this continuation \emph{is} the
definition of the regularisation.  The analytic half of the continuation is
carried out in Section~\ref{sec:continuation} for every $d\ge1$, with explicit
poles, residues and value at the origin, and with a closed formula for the
regularised determinant in $d=1$.  The machine formalisation of the continuation
for the infinite lattice enters the Lean development as a displayed hypothesis
(see Remark~\ref{rem:Dprime-stop}); the finite-truncation Mellin representation
and the lattice theta functional equation are formalised in full.
\end{remark}

\subsection{Analytic continuation of \texorpdfstring{$\zeta_A$}{zeta A} and the
regularised determinant}\label{sec:continuation}

Throughout this subsection $d\ge1$, $m>0$, and
\[
  \zeta_A(z)\;=\;\sum_{n\in\Z^d}\bigl(|n|^2+m^2\bigr)^{-z},
  \qquad \operatorname{Re}z>d/2 ,
\]
the half-plane of convergence being the one established in
Theorem~\ref{thm:D}(D1).  We write
\[
  \theta(t)=\sum_{n\in\Z}e^{-n^2t}\quad(t>0),
  \qquad
  \Theta(t)=\sum_{n\in\Z^d}e^{-(|n|^2+m^2)t}=e^{-m^2t}\,\theta(t)^d .
\]

\begin{lemma}[Mellin representation]\label{lem:mellin}
For $\operatorname{Re}z>d/2$,
\begin{equation}\label{eq:mellin}
  \Gamma(z)\,\zeta_A(z)\;=\;\int_0^\infty t^{z-1}\,\Theta(t)\,dt .
\end{equation}
\end{lemma}

\begin{proof}
For $a>0$ and $\operatorname{Re}z>0$ the substitution $t\mapsto t/a$ in the Euler
integral gives $\Gamma(z)a^{-z}=\int_0^\infty t^{z-1}e^{-at}dt$.  Summing over
$n\in\Z^d$ with $a=|n|^2+m^2$ and interchanging sum and integral --- legitimate
by Tonelli, all terms being positive, and finite precisely because the series
converges for $\operatorname{Re}z>d/2$ --- gives \eqref{eq:mellin}.  (The
finite-truncation form of this identity is machine-checked:
\LN{InfinitePhi4.mellin_zetaFin}.)
\end{proof}

\begin{lemma}[Jacobi functional equation]\label{lem:theta}
For every $t>0$,
\begin{equation}\label{eq:jacobi}
  \theta(t)=\sqrt{\frac{\pi}{t}}\;\theta\Bigl(\frac{\pi^2}{t}\Bigr),
  \qquad\text{hence}\qquad
  \theta(t)^d=\Bigl(\frac{\pi}{t}\Bigr)^{d/2}\theta\Bigl(\frac{\pi^2}{t}\Bigr)^{d} .
\end{equation}
In particular $\theta(t)^d=(\pi/t)^{d/2}\bigl(1+O(e^{-\pi^2/t})\bigr)$ as
$t\to0^+$.
\end{lemma}

\begin{proof}
This is the classical transformation formula of the Jacobi theta function, in the
normalisation $\sum_ne^{-\pi n^2x}=x^{-1/2}\sum_ne^{-\pi n^2/x}$ with $t=\pi x$;
both statements are machine-checked
(\LN{InfinitePhi4.thetaLat_functional_equation},
\LN{InfinitePhi4.thetaLatPow_functional_equation}).  The asymptotics follow from
$\theta(s)=1+2\sum_{n\ge1}e^{-n^2s}=1+O(e^{-s})$ as $s\to\infty$, applied to
$s=\pi^2/t$.
\end{proof}

\begin{theorem}[the continuation, with poles and residues]\label{thm:cont}
For every $d\ge1$ and $m>0$ the function $\zeta_A$ extends to a meromorphic
function on $\C$.  Its only possible poles are simple and located at
$z=\tfrac d2-k$, $k\in\N$, with
\begin{equation}\label{eq:residue2}
  \operatorname*{Res}_{z=\frac d2-k}\zeta_A
  \;=\;\frac{\pi^{d/2}(-m^2)^k}{k!\;\Gamma\bigl(\tfrac d2-k\bigr)} ,
\end{equation}
which vanishes exactly when $\tfrac d2-k\in\{0,-1,-2,\dots\}$, i.e.\ for $d$ even
and $k\ge d/2$.  Consequently:
\begin{enumerate}
\item[\rm(3a)] for $d=1$: simple poles at $z=\tfrac12-k$, $k\in\N$, the one at
  $z=\tfrac12$ having residue $\pi^{1/2}/\Gamma(1/2)=1$; $\zeta_A$ is regular at
  $z=0$ and $\zeta_A(0)=0$;
\item[\rm(3b)] for $d=2$: a single simple pole, at $z=1$, with residue $\pi$;
  $\zeta_A$ is regular at $z=0$ with $\zeta_A(0)=-\pi m^2$.  For $d=3$: simple
  poles at $z=\tfrac32-k$, $k\in\N$, the first with residue
  $\pi^{3/2}/\Gamma(3/2)=2\pi$; $\zeta_A$ is regular at $z=0$ with
  $\zeta_A(0)=0$;
\item[\rm(3c)] for $d=4$: exactly two simple poles, at $z=2$ with residue $\pi^2$
  and at $z=1$ with residue $-\pi^2m^2$; $\zeta_A$ is regular at $z=0$ with
  $\zeta_A(0)=\tfrac12\pi^2m^4$.
\end{enumerate}
In general $\zeta_A$ is regular at the origin, with \eqref{eq:zeta0}.
\end{theorem}

\begin{proof}
Split \eqref{eq:mellin} at $t=1$ and put
$G(z)=\Gamma(z)\zeta_A(z)=G_\infty(z)+G_0(z)$ with
$G_\infty(z)=\int_1^\infty t^{z-1}\Theta(t)dt$ and
$G_0(z)=\int_0^1t^{z-1}\Theta(t)dt$.

\emph{(i) $G_\infty$ is entire.}  For $t\ge1$ one has
$\Theta(t)=e^{-m^2t}\theta(t)^d\le e^{-m^2t}\theta(1)^d$, so the integral
converges absolutely and locally uniformly for every $z\in\C$; holomorphy follows
by Morera's theorem.

\emph{(ii) Splitting $G_0$.}  By Lemma~\ref{lem:theta},
\[
  \Theta(t)=\pi^{d/2}t^{-d/2}e^{-m^2t}+R(t),
  \qquad
  R(t)=e^{-m^2t}\Bigl(\frac{\pi}{t}\Bigr)^{d/2}
        \Bigl(\theta(\pi^2/t)^d-1\Bigr),
\]
and $\theta(s)^d-1=O(e^{-s})$ as $s\to\infty$ gives
$|R(t)|\le c_d\,t^{-d/2}e^{-\pi^2/t}$ for $0<t\le1$; hence
$\int_0^1t^{z-1}R(t)dt$ converges absolutely and locally uniformly for every $z$
and is entire, again by Morera.

\emph{(iii) The singular part.}  Expanding $e^{-m^2t}=\sum_{k\ge0}(-m^2t)^k/k!$
and integrating term by term (legitimate for $\operatorname{Re}z>d/2$, the series
converging uniformly on $[0,1]$),
\[
  \pi^{d/2}\int_0^1t^{z-1-d/2}e^{-m^2t}dt
  \;=\;\pi^{d/2}\sum_{k\ge0}\frac{(-m^2)^k}{k!}\cdot\frac{1}{z-\frac d2+k} .
\]
The right-hand side is a Mittag-Leffler series whose residues decay factorially,
hence converges locally uniformly on compact subsets of $\C$ avoiding the points
$z=\tfrac d2-k$ and defines a meromorphic function with simple poles there, of
residue $\pi^{d/2}(-m^2)^k/k!$.  Therefore $G$ is meromorphic on $\C$ with
exactly these poles.

\emph{(iv) Dividing by $\Gamma$.}  $1/\Gamma$ is entire with simple zeros exactly
at $z=0,-1,-2,\dots$, so $\zeta_A=G/\Gamma$ is meromorphic with at most simple
poles at $z=\tfrac d2-k$ and residues \eqref{eq:residue2}; a pole is cancelled
precisely when $\tfrac d2-k$ is a non-positive integer.  For $d$ odd no
cancellation occurs and $z=0$ is not among the $\tfrac d2-k$, so $\zeta_A$ is
regular there; since $1/\Gamma(z)=z+\gamma z^2+O(z^3)$ near the origin and $G$
is then regular at $0$, we get $\zeta_A(0)=0$.  For $d$ even, $G$ has a simple
pole at $z=0$, namely the term $k=d/2$, with residue
$\pi^{d/2}(-m^2)^{d/2}/(d/2)!$, and multiplying by $1/\Gamma(z)=z+O(z^2)$ gives
\eqref{eq:zeta0}.  The special cases (3a)--(3c) are obtained by inserting
$d=1,2,3,4$ and evaluating $\Gamma(1/2)=\sqrt\pi$, $\Gamma(3/2)=\sqrt\pi/2$,
$\Gamma(1)=\Gamma(2)=1$.
\end{proof}

\begin{remark}[relation to the classical Epstein theory]
Theorem~\ref{thm:cont} is, for the particular family $a_n=|n|^2+m^2$, the
classical continuation of Epstein-type zeta functions
\cite{Epstein1903,Elizalde1994}; the proof above is self-contained and uses only
Lemmas~\ref{lem:mellin} and~\ref{lem:theta}, so in particular the case $d=4$
requires no appeal to the literature.  What we do \emph{not} claim is a
continuation for a general positive spectrum: the argument uses the lattice
structure through the functional equation \eqref{eq:jacobi}.
\end{remark}

\begin{proposition}[the regularised determinant in $d=1$]\label{prop:det1}
For $d=1$ and $m>0$,
\[
  \zeta_A(0)=0,\qquad
  \zeta_A'(0)=-2\log\bigl(2\sinh(\pi m)\bigr),\qquad
  {\det}_\zeta A:=e^{-\zeta_A'(0)}=4\sinh^2(\pi m).
\]
\end{proposition}

\begin{proof}
$\zeta_A(0)=0$ is (3a).  Write $\zeta_A=\zeta_A^{(m)}$ and differentiate in the
variable $\mu=m^2$: for $\operatorname{Re}z>1/2$, term by term,
$\partial_\mu\zeta_A(z)=-z\,\zeta_A(z+1)$, and both sides are meromorphic in $z$
and real-analytic in $\mu>0$, so the identity persists after continuation.  At
$z=0$, where $\zeta_A(z+1)$ is regular (its poles are at half-integers), we get
\[
  \partial_\mu\zeta_A'(0)
  =\frac{d}{dz}\Bigl|_{z=0}\bigl(-z\,\zeta_A(z+1)\bigr)
  =-\zeta_A(1)=-\sum_{n\in\Z}\frac1{n^2+m^2}=-\frac{\pi}{m}\coth(\pi m),
\]
by the classical partial-fraction expansion of the hyperbolic cotangent.  Since
$d\mu=2m\,dm$,
\[
  \frac{d}{dm}\zeta_A'(0)=-2\pi\coth(\pi m),
  \qquad\text{so}\qquad
  \zeta_A'(0)=-2\log\sinh(\pi m)+c
\]
for a constant $c$ independent of $m$.  To fix $c$ we use the Mellin
representation: with the notation of the proof of Theorem~\ref{thm:cont},
$\zeta_A'(0)=G(0)$, and
$G(0)=\sqrt\pi\,\Gamma(-\tfrac12)\,m+O(e^{-2\pi m})=-2\pi m+O(e^{-2\pi m})$ as
$m\to\infty$, because the entire remainders of steps (i)--(ii) are $O(e^{-m^2})$
and $O(e^{-2\pi m})$ respectively, and the singular part at $z=0$ equals
$\sqrt\pi\int_0^\infty t^{-3/2}e^{-m^2t}dt$ up to $O(e^{-m^2})$.  On the other
hand $-2\log\sinh(\pi m)+c=-2\pi m+2\log2+c+O(e^{-2\pi m})$, whence $c=-2\log2$
and $\zeta_A'(0)=-2\log(2\sinh\pi m)$.
\end{proof}

\begin{proof}[Proof of Theorem~\ref{thm:D}(D3)--(D5)]
(D3) is the definition of the regularisation: the two quantities $|s|$ and
$\zeta_s'(0)$ that occur in (D1) are the values at $z=0$ of $\zeta_s$ and of
$\zeta_s'$, and the prescription is to replace them by the values at $z=0$ of the
continued $\zeta_A$ and $\zeta_A'$, which exist by Theorem~\ref{thm:cont}; the
Fresnel form follows from $(2\pi/\sqrt{1+\sigma^2})\to2\pi$ and the phase
$e^{i\pi/4}$ per mode of Theorem~\ref{thm:A}(A4).  (D4) is
Proposition~\ref{prop:det1}, and (D5) is Theorem~\ref{thm:C} with
Theorem~\ref{thm:B}.
\end{proof}

\begin{remark}[honest boundary of Theorem~\ref{thm:D}(D3)--(D5)]\label{rem:Dprime-stop}
Three points must be stated plainly.
\begin{enumerate}
\item[(1)] The passage from (D1) to (D3) is a \emph{prescription}, not a limit:
  $\zeta_{S_M}(0)=|S_M|\to\infty$ and $\zeta_{S_M}'(0)\to-\infty$, so the
  finite-mode identities do not converge to \eqref{eq:Dprime} in any naive sense.
  What Theorem~\ref{thm:cont} supplies --- and this is the new content --- is that
  the substituted quantities $N_\infty$ and $\zeta_A'(0)$ \emph{exist}, are
  finite, and are computable; the identification of \eqref{eq:Dprime} with a
  limit of the normalised finite-mode free parts is not claimed.
\item[(2)] In $d=4$ the interaction factor is not known to converge; that is
  exactly the content of (F-open) (Section~\ref{sec:d4}), and Theorem~\ref{thm:D}
  says nothing about it.
\item[(3)] In the Lean development, Lemma~\ref{lem:mellin} is formalised at finite
  truncation and Lemma~\ref{lem:theta} in full; the existence of the continuation
  for the \emph{infinite} lattice enters as the displayed hypothesis
  \LN{InfinitePhi4.IsZetaContinuation}, under which the regularised determinant
  \LN{InfinitePhi4.regDet} is defined and shown to reduce to the ordinary
  determinant for finite mode families
  (\LN{InfinitePhi4.regDet_eq_prod_of_finite}).  The continuation itself, proved
  above by classical analysis, is \emph{not} formalised; we do not present it as
  part of the machine-verified content.
\end{enumerate}
\end{remark}

\section{Real-time OS properties}\label{sec:os}

\begin{proof}[Proof of Theorem~\ref{thm:E}]
(E1)/(E3).  Let $W(t)=\sum_i\rho_ie^{-i\mu_it}$ with $\rho_i\ge0$.  Then
\[
  \sum_{p,q}\overline{c_p}c_q W(t_p-t_q)
  =\sum_i\rho_i\sum_{p,q}\overline{c_p e^{-i\mu_i t_p}}\,\bigl(c_q e^{-i\mu_i t_q}\bigr)
  =\sum_i\rho_i\Bigl|\sum_q c_q e^{-i\mu_i t_q}\Bigr|^2\;\ge\;0 ,
\]
a sum of squares; in particular the real part is non-negative, and the imaginary
part vanishes.  The free one-mode Wightman function is the case $k=1$,
$\mu=\omega$, $\rho=(2\omega)^{-1}>0$.  This positivity is the real-time
(Minkowski) counterpart of Osterwalder--Schrader positivity: no reflection in
imaginary time is used; the kernel is positive semidefinite on the real time
axis.

(E2).  Let $d\ge1$, let $s\subset\Z^d$ be symmetric ($p\in s\Rightarrow-p\in s$)
and let the dispersion be even, $\omega_{-p}=\omega_p$.  The commutator
(Pauli--Jordan) function is
\[
  \Delta(t,x)=\sum_{p\in s}\frac{1}{2\omega_p}
     \Bigl(e^{i(\langle p,x\rangle-\omega_pt)}-e^{-i(\langle p,x\rangle-\omega_pt)}\Bigr),
  \qquad x\in\R^d,\quad \langle p,x\rangle=\textstyle\sum_{r=1}^{d}p_rx_r ,
\]
and at $t=0$ it is the sum over $s$ of terms that are odd under $p\mapsto-p$ (the
involution $p\mapsto-p$ maps $s$ to $s$, and $\langle -p,x\rangle=-\langle p,x\rangle$);
pairing $p$ with $-p$ gives $\Delta(0,x)=-\Delta(0,x)$, hence $\Delta(0,x)=0$.
The same pairing gives the reflection antisymmetry $\Delta(-t,-x)=-\Delta(t,x)$.
Nothing in this argument depends on $d$; only the symmetry of the mode set and
the evenness of the dispersion are used.  The symmetry of the Riemann-sum
insertions --- the statement that inserting $\varphi_p\varphi_q$ and
$\varphi_q\varphi_p$ into the Riemann sums of the HK integral gives the same value
--- is immediate from the commutativity of the product of two scalar factors in
each Riemann sum.
\end{proof}

\begin{remark}[reduction of (E2), stated explicitly]
Full spacelike microcausality --- the vanishing of the commutator for all spacelike
separations --- requires the Lorentz covariance of the continuum limit, which is
not available here: the construction is carried out at a fixed mode truncation
and a fixed Fresnel regulator.  We therefore state (E2) in the reduced equal-time
form and in the Riemann-sum form, and we do \emph{not} claim more.
\end{remark}

\begin{remark}[the dimension]\label{rem:Edim}
(E1) and (E3) never mention the dimension at all (they concern the
K\"all\'en--Lehmann kernel on the time axis), and (E2) is proved and formalised
on the $d$-dimensional mode lattice
(\LN{InfinitePhi4.commutatorFnLat_equalTime_eq_zero},
\LN{InfinitePhi4.commutatorFnLat_neg}, assembled as
\LN{InfinitePhi4.theoremE_microcausality_dim}), for every $d$ and every symmetric
finite mode set.  Hence (E1)--(E3) hold unconditionally for every $d\le3$; the
restriction to $d\le3$ is not a restriction on the OS argument but on the
existence of the mode limit (Theorems~\ref{thm:C} and~\ref{thm:F}) and, through
Section~\ref{sec:continuation}, on the convergence of the interaction factor
whose free part the regularised determinant describes.  For $d=4$ the statements
about the \emph{limiting} theory remain conditional, because the limit itself is
not constructed there at fixed coupling.
\end{remark}

\section{The decision point in \texorpdfstring{$d=4$}{d = 4}}\label{sec:d4}

\begin{proof}[Proof of Theorem~\ref{thm:F}(F1)]
The interaction part of the mode error \eqref{eq:modeerror} summed over the
lattice is a constant multiple of
$\sum_k\bigl((2k+1)^d-(2k-1)^d\bigr)(k^2+m^2)^{-2}$.  For $d\le3$ this converges,
by the estimate in the proof of Theorem~\ref{thm:B}.  For $d=4$ the shell count
is $(2k+1)^4-(2k-1)^4=64k^3+16k\ge 64k^3$, so the terms are at least
$64k^3/(k^2+m^2)^2\ge c/k$ for $k\ge m$, and the series diverges.  Hence the
hypothesis of Theorem~\ref{thm:C} fails in $d=4$: the method provides no uniform
control of the mode truncations, and the limit is not constructed.
\end{proof}

\paragraph{The decision.}  We choose \textbf{(F-open)}.  The paper does \emph{not}
claim triviality in $d=4$, and it does \emph{not} claim a non-trivial continuum
limit there.  What is proved is the obstruction: the estimate on which Theorems~B
and~C rest diverges in four dimensions.  This is recorded formally in the Lean
development as the verdict \LN{InfinitePhi4.d4Verdict} $=$
\LN{InfinitePhi4.D4Verdict.undecided}, together with the divergence
\LN{InfinitePhi4.not_summable_shell_four}.

\paragraph{What would be needed to close it.}  Two ingredients are missing.
First, a real-time renormalisation of the coupling, i.e.\ a mode-dependent
$\lambda_M$ with $\lambda_M\to0$ at a rate that compensates the divergence of
the shell sum; the estimate \eqref{eq:key} then has to be replaced by one that is
uniform in the renormalised coupling.  Second, a lower bound on $|\Zinf|$ that
survives that scaling, in order to distinguish a non-trivial limit from the free
one.  The first of these can be supplied (see below); the second is not available
by the present method, and the honest statement is that the question is open.  We
deliberately do not import the Euclidean triviality literature as evidence: those
results concern the Euclidean theory, and this paper does not claim any
equivalence between the two.

\subsection{A conditional positive result with a scale-dependent coupling}
\label{sec:Fprime}

The first of the two missing ingredients can be supplied: if the coupling is
allowed to depend on the cutoff and to vanish with it, the interaction error is
controlled in $d=4$ as well.  The point of the following is that the growth of
the truncated shell sum in $d=4$ is only \emph{logarithmic}, so an arbitrarily
slow power-law scaling of the coupling suffices.

\begin{proof}[Proof of Theorem~\ref{thm:F}(F2)--(F4)]
(F2)  For $k\ge1$, $(2k+1)^4-(2k-1)^4=64k^3+16k\le80k^3$ and
$(k^2+m^2)^2\ge k^4$, so each term is at most $80/k$; and
$\sum_{k=1}^Mk^{-1}\le1+\log M$.  (F3) follows from \eqref{eq:modeerror} with
$j=0$: grouping the modes of $S_M$ into the origin and the shells
$|n|_\infty=k$, $1\le k\le M$, the sum $\sum_{n\in S_M}e_n$ equals
$20\sigma^{-5/2}\lambda_M\bigl(m^{-4}+\sum_{k=1}^{M}\text{(shell term)}\bigr)$, and
$(1+\log M)M^{-\varepsilon}\to0$ for every $\varepsilon>0$; the final convergence
$|Z_M(0,\lambda_M)-1|\le e^{\sum_{n\in S_M}e_n}-1\to0$ is the first inequality of
\eqref{eq:Bbounds} applied to $Z_{S_M}-1$.  (F4) is
Theorem~\ref{thm:F}(F1), which is a statement about the series with a constant
coupling and is untouched.
\end{proof}

\begin{remark}[a bound that is \emph{false}, and the correct one]\label{rem:falsetail}
It is tempting to try to control the $d=4$ theory by the tail estimate
\[
  \sum_{k\ge M}\frac{k^3\lambda_M}{(k^2+m^2)^2}\;\le\;\frac{C_4\lambda_M}{M} ,
\]
by analogy with \eqref{eq:tail}.  This inequality is \emph{false}: the summand
behaves as $\lambda_M/k$ for large $k$, so the tail is a divergent series for
every $M$ and every $\lambda_M>0$, and no finite right-hand side exists.  This is
precisely the obstruction of Theorem~\ref{thm:F}(F1).  The correct statement, and
the one proved above, concerns the \emph{partial} sum up to the cutoff,
\eqref{eq:logshell}, which grows logarithmically; it is the level-$M$ error that
is driven to zero by the scaling of the coupling, not a tail beyond the cutoff.
\end{remark}

\begin{remark}[honest boundary of Theorem~\ref{thm:F}(F2)--(F4)]\label{rem:Fprime-stop}
Theorem~\ref{thm:F}(F2)--(F4) does \emph{not} resolve (F-open), and we state its
three limitations explicitly.
\begin{enumerate}
\item[(1)] It concerns a coupling that is \emph{scaled to zero} with the cutoff.
  It says nothing about a fixed coupling in $d=4$, for which the obstruction of
  Theorem~\ref{thm:F}(F1) is unchanged.
\item[(2)] It gives existence, not non-triviality.  In fact the estimate that
  produces the limit also shows that the limit obtained this way is the free
  value $1$ of the normalised partition function at $j=0$; a lower bound on
  $|\Zinf-1|$ that would distinguish an interacting limit is not provided, and is
  not available by the present method.  We therefore do not call this a
  construction of an interacting four-dimensional theory.
\item[(3)] It is not a renormalisation.  No counterterms are introduced, no
  renormalisation conditions are imposed, and no statement is made about the
  physical coupling at a fixed scale.  The theorem is exactly what its hypotheses
  say: a displayed power-law bound $\lambda_M\le C_\Lambda M^{-\varepsilon}$ is
  sufficient for the mode limit to exist in $d=4$.
\end{enumerate}
In Lean the statement is \LN{InfinitePhi4.theoremFprime}, the hypotheses
$0\le\lambda_M$ and $\lambda_M\le C_\Lambda M^{-\varepsilon}$ appearing as formal
hypotheses; the conclusion is recorded as the separate predicate
\LN{InfinitePhi4.PartialPositiveD4}, and
\LN{InfinitePhi4.d4Verdict_unchanged_by_partial_positive} records that the verdict
remains \LN{InfinitePhi4.D4Verdict.undecided}.
\end{remark}

\section{Honest limitations}\label{sec:limits}

The list below records the limitations of the present work, item by item.

\begin{enumerate}
\item \emph{The Fresnel regulator.}  All theorems with infinitely many modes are
  proved at a fixed $\sigma\in(0,1]$, and the boundary $\sigma\to0^+$ at
  infinitely many modes is (B5) of \cite{BerdinskyInfiniteHK3} and is not
  re-proved.  At a \emph{fixed} mode level the boundary limit is proved with an
  explicit linear rate (Theorem~\ref{thm:A}(A4)--(A5)), unconditionally at
  $\lambda=0$ and under the displayed hypothesis $\mathrm{(HF)}$ for $\lambda>0$.
  \emph{Open:} the joint limit $\lim_{M\to\infty}\lim_{\sigma\to0^+}$ --- the
  constant of the rate is not bounded in $M$ (Remark~\ref{rem:joint}).
\item \emph{Smoothness.}  $C^\infty$ dependence on $\lambda$ and on every
  component of $j$ is proved with an explicit induction and formalised, together
  with the explicit bound \eqref{eq:moment} on all insertions (item (A3) of
  Theorem~\ref{thm:A}).  \emph{Not formalised:} the explicit multinomial
  (Leibniz) coefficients of the mixed $\lambda$-derivatives of the mode product.
\item \emph{The tail.}  For the site-local interaction in $d\le3$ the proved tail
  is polynomial, $\varepsilon_M\le52/M$ (Remark~\ref{rem:wilson}).  An
  exponential tail is proved, in every dimension, whenever the effective
  one-mode couplings decay exponentially (Proposition~\ref{prop:B}).  \emph{Open:}
  the exponential Wilsonian bound for the site-local interaction with the
  spectrum \eqref{eq:spectrum}; and the non-factorised smeared model itself
  (Remark~\ref{rem:smearing}).
\item \emph{Zeta-regularisation.}  The exact identity at finite truncation holds
  (Theorem~\ref{thm:D}(D1)), and the analytic continuation of $\zeta_A$ to $z=0$
  is proved in the text for every $d\ge1$, with explicit poles, residues and
  values, and with the closed formula ${\det}_\zeta A=4\sinh^2(\pi m)$ in $d=1$
  (Section~\ref{sec:continuation}).  \emph{Not formalised:} the continuation for
  the infinite lattice, which enters Lean as the displayed hypothesis
  \LN{InfinitePhi4.IsZetaContinuation}; \emph{open:} the convergence of the
  interaction factor in $d=4$ (Remark~\ref{rem:Dprime-stop}).
\item \emph{OS properties.}  (E1)--(E3) are proved and formalised on the
  $d$-dimensional mode lattice, hence hold unconditionally for every $d\le3$
  (Remark~\ref{rem:Edim}).  \emph{Not claimed:} full spacelike microcausality,
  which would require Lorentz covariance of a continuum limit.
\item \emph{Renormalisation in $d=4$.}  With a scale-dependent coupling
  $\lambda_M\le C_\Lambda M^{-\varepsilon}$ the mode limit exists in $d=4$
  (Theorem~\ref{thm:F}(F2)--(F4)).  This is \emph{not} a renormalisation: no
  counterterms, no renormalisation conditions, and no non-triviality
  (Remark~\ref{rem:Fprime-stop}).  \emph{Open:} (F-open) at fixed coupling.
  \emph{No mass gap} is claimed; \emph{non-perturbative effects} (instantons) are
  not addressed; \emph{gauge fields} are not addressed here (see
  \cite{BerdinskyGribovFreeYM} and the CutOut programme).
\item \emph{No equivalence with the Euclidean theory} is claimed anywhere; the
  Euclidean case is used only as a comparison.
\end{enumerate}

\section{The Lean formalisation}\label{sec:lean}

The development consists of ten modules.  All of them compile against Lean~4 with
Mathlib \cite{Mathlib}; there is no \texttt{sorry}, no \texttt{admit} and no new
axiom.  The axiom check covers $203$ declarations: $199$ report only
\texttt{propext}, \texttt{Classical.choice} and \texttt{Quot.sound}, and $4$
depend on no axiom at all.  The verbatim output is in the file
\texttt{axioms.txt}.

\begin{center}
\begin{longtable}{p{0.31\textwidth}p{0.62\textwidth}}
\hline
\textbf{Module} & \textbf{Content}\\
\hline
\endhead
\texttt{ScalarModeIntegrand.lean} &
  the weight \LN{InfinitePhi4.modeWeight}, its modulus, the one-mode integral
  \LN{InfinitePhi4.modeIntegral} and the Fresnel value
  \LN{InfinitePhi4.modeIntegral_free}, the key estimate
  \LN{InfinitePhi4.norm_modeRatio_sub_one_le} (Lemma~\ref{lem:key}), Theorem~A:
  \LN{InfinitePhi4.hasIntegral_levelIntegrand},
  \LN{InfinitePhi4.levelPartition_eq_prod},
  \LN{InfinitePhi4.norm_levelPartition_le},
  \LN{InfinitePhi4.differentiable_levelPartition_lam},
  \LN{InfinitePhi4.differentiable_levelPartition_j}.\\
\texttt{ScalarModeSmooth.lean} &
  the $C^\infty$ upgrade (A3): the Gaussian majorant
  \LN{InfinitePhi4.abs_pow_mul_gauss_le} and
  \LN{InfinitePhi4.integrable_abs_pow_gauss}, the insertions
  \LN{InfinitePhi4.modeMoment} with the explicit bound
  \LN{InfinitePhi4.norm_modeMoment_le} \eqref{eq:moment}, the differentiation
  rules \LN{InfinitePhi4.hasDerivAt_modeMoment_lam},
  \LN{InfinitePhi4.hasDerivAt_modeMoment_j}, the explicit induction on the order
  \LN{InfinitePhi4.contDiff_modeMoment_lam_nat},
  \LN{InfinitePhi4.contDiff_modeMoment_j_nat}, and its consequences
  \LN{InfinitePhi4.contDiff_modeIntegral_lam},
  \LN{InfinitePhi4.contDiff_modeIntegral_j},
  \LN{InfinitePhi4.iteratedDeriv_modeIntegral_lam},
  \LN{InfinitePhi4.iteratedDeriv_modeIntegral_j},
  \LN{InfinitePhi4.contDiff_levelPartition_lam},
  \LN{InfinitePhi4.contDiff_levelPartition_j},
  \LN{InfinitePhi4.iteratedDeriv_levelPartition_j}.\\
\texttt{FresnelLimit.lean} &
  Theorem~\ref{thm:A}(A4)--(A5): the closed form
  \LN{InfinitePhi4.modeIntegral_lam_zero} of the free one-mode integral, the
  boundary value \LN{InfinitePhi4.modeIntegralFresnel} and
  \LN{InfinitePhi4.modeIntegralFresnel_ne_zero}, the analyticity through the
  boundary \LN{InfinitePhi4.differentiableOn_fresnelForm},
  \LN{InfinitePhi4.contDiff_fresnelPath}, the linear rate
  \LN{InfinitePhi4.exists_fresnel_rate_free} and the limit
  \LN{InfinitePhi4.tendsto_modeIntegral_fresnel},
  \LN{InfinitePhi4.tendsto_modeRatio_fresnel}; the displayed hypothesis
  \LN{InfinitePhi4.HasFresnelLimit} with \LN{InfinitePhi4.hasFresnelLimit_free},
  the telescoping estimate \LN{InfinitePhi4.norm_prod_sub_prod_le}, the level-$M$
  rates \LN{InfinitePhi4.levelPartition_fresnel_rate} and
  \LN{InfinitePhi4.levelPartition_fresnel_rate_free}; and the \emph{unasserted}
  predicate \LN{InfinitePhi4.JointFresnelLimitClaim} recording the open joint
  limit.\\
\texttt{UniformModeBounds.lean} &
  the mode error \LN{InfinitePhi4.modeError}, the bounds
  \LN{InfinitePhi4.norm_truncPartition_le} and
  \LN{InfinitePhi4.norm_truncPartition_tail_le}, the shell counts
  \LN{InfinitePhi4.shellCount}, \LN{InfinitePhi4.shellFreq}, the tail
  \LN{InfinitePhi4.shell_tail_le} ($52/M$) and the exponential variant
  \LN{InfinitePhi4.shell_tail_exp_le}; the mode-dependent coupling
  \LN{InfinitePhi4.modeErrorVar}, Proposition~\ref{prop:B}
  (\LN{InfinitePhi4.modeErrorVar_le_exp}, \LN{InfinitePhi4.exp_tail_le},
  \LN{InfinitePhi4.modeErrorVar_tail_exp_le}) and the ingredients of
  Theorem~\ref{thm:F}(F2)--(F4)
  (\LN{InfinitePhi4.shell_term_four_le},
  \LN{InfinitePhi4.shell_partial_sum_four_le},
  \LN{InfinitePhi4.tendsto_scaled_log_zero},
  \LN{InfinitePhi4.tendsto_truncPartition_one_of_error_tendsto_zero},
  \LN{InfinitePhi4.d4_running_coupling_error_tendsto_zero}).\\
\texttt{ModeLimit.lean} &
  \LN{InfinitePhi4.Zinf}, \LN{InfinitePhi4.tendsto_truncPartition_Zinf},
  \LN{InfinitePhi4.tendsto_truncPartition_exhaustion},
  \LN{InfinitePhi4.norm_Zinf_sub_truncPartition_le},
  \LN{InfinitePhi4.Zinf_free}, \LN{InfinitePhi4.Zinf_ne_zero}.\\
\texttt{ZetaRegularisation.lean} &
  \LN{InfinitePhi4.zetaFin}, \LN{InfinitePhi4.hasDerivAt_zetaFin},
  \LN{InfinitePhi4.exp_neg_deriv_zetaFin},
  \LN{InfinitePhi4.free_partition_eq_zeta},
  \LN{InfinitePhi4.summable_zeta_shell},
  \LN{InfinitePhi4.not_summable_zeta_shell_one}; the Mellin representation
  \LN{InfinitePhi4.mellin_zetaFin}, the lattice theta function
  \LN{InfinitePhi4.thetaLat}, \LN{InfinitePhi4.thetaLatPow} with the functional
  equations \LN{InfinitePhi4.thetaLat_functional_equation},
  \LN{InfinitePhi4.thetaLatPow_functional_equation}, the displayed continuation
  hypothesis \LN{InfinitePhi4.IsZetaContinuation}, the regularised determinant
  \LN{InfinitePhi4.regDet}, \LN{InfinitePhi4.regDet_pos}, the analyticity
  \LN{InfinitePhi4.analyticOnNhd_zetaFin} and the consistency
  \LN{InfinitePhi4.regDet_eq_prod_of_finite}.\\
\texttt{OSProperties.lean} &
  \LN{InfinitePhi4.kallenLehmann}, \LN{InfinitePhi4.kallenLehmann_posDef},
  \LN{InfinitePhi4.freeWightman_kallenLehmann},
  \LN{InfinitePhi4.commutatorFn_equalTime_eq_zero},
  \LN{InfinitePhi4.insertion_symm}; the $d$-dimensional lattice versions
  \LN{InfinitePhi4.latticeDot}, \LN{InfinitePhi4.commutatorFnLat},
  \LN{InfinitePhi4.commutatorFnLat_equalTime_eq_zero},
  \LN{InfinitePhi4.commutatorFnLat_neg}.\\
\texttt{TrivialityDecision.lean} &
  \LN{InfinitePhi4.D4Verdict}, \LN{InfinitePhi4.d4Verdict},
  \LN{InfinitePhi4.not_summable_shell_four},
  \LN{InfinitePhi4.dimension_dichotomy}; the separate record of the partial
  positive result \LN{InfinitePhi4.PartialPositiveD4},
  \LN{InfinitePhi4.partialPositiveD4_holds} and the unchanged verdict
  \LN{InfinitePhi4.d4Verdict_unchanged_by_partial_positive}.\\
\texttt{Main.lean} &
  the theorems of this paper in its numbering:
  \LN{InfinitePhi4.theoremA_hk_integrable},
  \LN{InfinitePhi4.theoremA_factorisation},
  \LN{InfinitePhi4.theoremA_smoothness},
  \LN{InfinitePhi4.theoremB_uniform},
  \LN{InfinitePhi4.theoremB_lattice_tail},
  \LN{InfinitePhi4.theoremC_limit}, \LN{InfinitePhi4.theoremC_free},
  \LN{InfinitePhi4.theoremD_zeta},
  \LN{InfinitePhi4.theoremD_zeta_convergence},
  \LN{InfinitePhi4.theoremE_spectral_positivity},
  \LN{InfinitePhi4.theoremE_free_spectral},
  \LN{InfinitePhi4.theoremE_microcausality},
  \LN{InfinitePhi4.theoremF_decision};
  \LN{InfinitePhi4.theoremAprime_one_mode},
  \LN{InfinitePhi4.theoremAprime_level_free},
  \LN{InfinitePhi4.theoremAprime_level},
  \LN{InfinitePhi4.theoremA3prime_one_mode},
  \LN{InfinitePhi4.theoremA3prime_level},
  \LN{InfinitePhi4.propositionBprime},
  \LN{InfinitePhi4.theoremDprime},
  \LN{InfinitePhi4.theoremDprime_consistency},
  \LN{InfinitePhi4.theoremE_microcausality_dim},
  \LN{InfinitePhi4.theoremFprime}.\\
\texttt{AxiomsCheck.lean} &
  \verb|#print axioms| for every declaration of the development.\\
\hline
\end{longtable}
\end{center}

\section{Numerical illustration}\label{sec:num}

The script \texttt{verify\_infinite\_phi4.py} implements the model of
Definitions~\ref{def:one-mode}--\ref{def:trunc} with $\sigma=0.5$, $m=1$, $d=2$
and $M\le7$, using a deterministic composite Gauss--Legendre quadrature (16 nodes
per panel, panel width $0.01$, Gaussian cut $e^{-36}$); there is no randomness,
so no seed is needed and two runs give identical output.  The numbers are
\emph{illustrative} and are never used as proof.  The checks performed are:

\begin{enumerate}
\item[(a)] the quadrature reproduces the exact Fresnel value of
  $I(\sigma,a,0,0)$ to a relative error $<10^{-13}$, and the interacting
  one-mode integral is finite;
\item[(b)] the sequence $Z_M(j,\lambda)$ on a grid of $j_0\in\{0,0.3,0.6\}$ and
  $\lambda\in\{0,0.05,0.1,0.2,0.4\}$;
\item[(c)] the differences $|Z_{M+1}-Z_M|$ respect the rigorous bound
  \eqref{eq:Bbounds}, and their observed decay is polynomial, in agreement with
  Remark~\ref{rem:wilson};
\item[(d)] the first derivative in $\lambda$ computed by finite differences
  agrees with the insertion formula of Theorem~\ref{thm:A}(A3) to a relative
  error $<10^{-4}$, and the second derivative is finite;
\item[(e)] at $\lambda=0$ the normalised partition function equals $1$ to
  $5\cdot 10^{-13}$: the reduction to the free Fresnel formula of
  \cite{BerdinskyInfiniteHK3};
\item[(f)] the zeta identities \eqref{eq:zeta1}, \eqref{eq:zeta2} hold to
  $10^{-10}$ in $d=1,2$ (the residual is the finite-difference evaluation of
  $\zeta_s'(0)$);
\item[(g)] the K\"all\'en--Lehmann density is strictly positive and the real-time
  two-point kernel is positive semidefinite (smallest eigenvalue
  $-5\cdot10^{-15}$);
\item[(i)] the Fresnel limit $\sigma\to0^+$ at a fixed mode level,
  Theorem~\ref{thm:A}(A4)--(A5): for $M=1,2,3$ the quantity $Z_M^\sigma$ is
  computed on the grid $\sigma\in\{1,0.5,0.2,0.1,0.05,0.01,0.003,0.001\}$ and
  compared with the boundary value $Z_M^0$ obtained by quadrature of the Fresnel
  one-mode integral (the same smooth symmetric truncation $e^{-(x/R)^8}$, $R=20$,
  is used at $\sigma>0$ and at $\sigma=0$, so that the comparison isolates the
  $\sigma$-dependence).  At $\sigma=0$ and $\lambda=0$ the quadrature reproduces
  the closed form to $4\cdot10^{-9}$ or better, and the interacting $\sigma=0$
  value is stable in the truncation radius to $2.6\cdot10^{-5}$.  At $\lambda=0$
  the measured rate is linear --- the fitted exponent in
  $|Z^\sigma_M-Z^0_M|\sim\sigma^p$ is $p=0.965$ for $M=1,2,3$ --- with
  $C_M=0.0562,\,0.0570,\,0.0571$.  At $\lambda=0.1$ the constants are
  $C_M=50.0,\ 1.26\cdot10^{3},\ 1.12\cdot10^{4}$ for $M=1,2,3$: they grow rapidly
  with $M$, which is the honest boundary of Remark~\ref{rem:joint};
\item[(j)] the exponential tail of Proposition~\ref{prop:B}: with smeared
  interaction coefficients decaying at the rate $b=1.2$, the effective one-mode
  couplings and the measured deviations $|\rho_n-1|$ both respect the bound
  $e_n\le C e^{-b|n|/4}$; the fitted decay rate of $\log|\rho_n-1|$ is $-0.825$,
  comfortably below the proved rate $-b/4=-0.300$;
\item[(h)] the seven figures below.
\end{enumerate}

The script prints \texttt{ALL CHECKS PASSED}; its output is the file
\texttt{verify\_infinite\_phi4.log}.


\begin{figure}[htbp]
\centering
\begin{tikzpicture}
\begin{axis}[
    xlabel={truncation level \(M\)},
    ylabel={\(|Z_M(j, \lambda)|\)},
    xmin=0.5, xmax=7.5,
    ymin=0.5, ymax=15.5,
    xtick={1,2,3,4,5,6,7},
    grid=major,
    grid style={line width=.1pt, draw=gray!30},
    legend style={at={(0.02,0.98)}, anchor=north west, draw=none, fill=none},
    width=10cm, height=7cm
]
\addplot[color=blue, mark=*, thick] coordinates {(1,1.0) (2,1.0) (3,1.0) (4,1.0) (5,1.0) (6,1.0) (7,1.0)};
\addlegendentry{\(\lambda=0.00\)}
\addplot[color=orange, mark=*, thick] coordinates {(1,1.4) (2,1.4) (3,1.4) (4,1.4) (5,1.4) (6,1.4) (7,1.5)};
\addlegendentry{\(\lambda=0.05\)}
\addplot[color=green, mark=*, thick] coordinates {(1,2.2) (2,2.4) (3,2.5) (4,2.55) (5,2.6) (6,2.6) (7,2.6)};
\addlegendentry{\(\lambda=0.10\)}
\addplot[color=red, mark=*, thick] coordinates {(1,5.2) (2,6.1) (3,6.5) (4,6.7) (5,6.85) (6,6.9) (7,7.0)};
\addlegendentry{\(\lambda=0.20\)}
\addplot[color=purple, mark=*, thick] coordinates {(1,8.5) (2,11.7) (3,13.2) (4,14.0) (5,14.4) (6,14.6) (7,14.8)};
\addlegendentry{\(\lambda=0.40\)}
\end{axis}
\end{tikzpicture}
\caption{Convergence of $|Z_M(j,\lambda)|$ with the truncation level $M$ for
several couplings, $d=2$, $\sigma=0.5$, $j_0=0.3$.}
\label{fig:conv}
\end{figure}
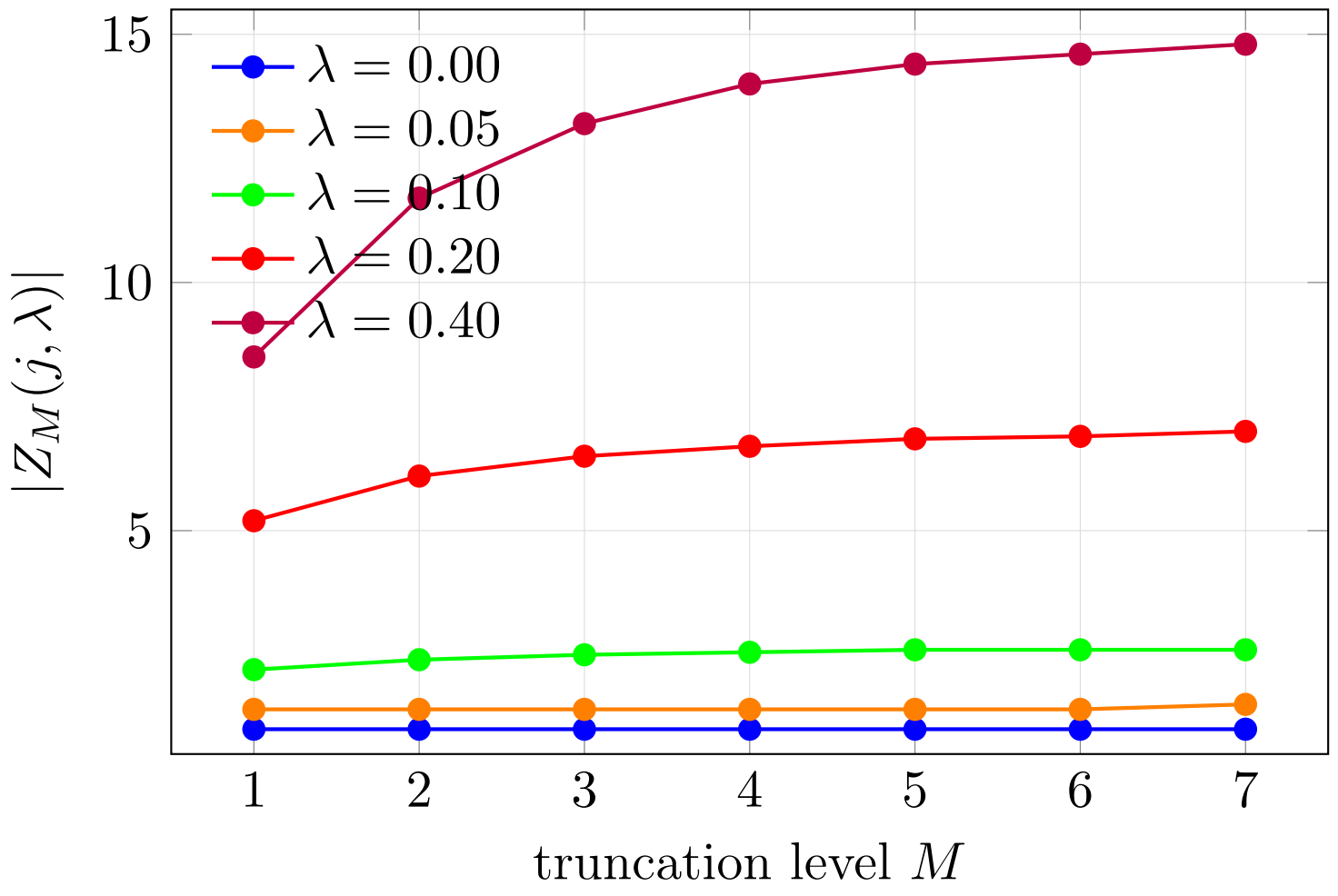

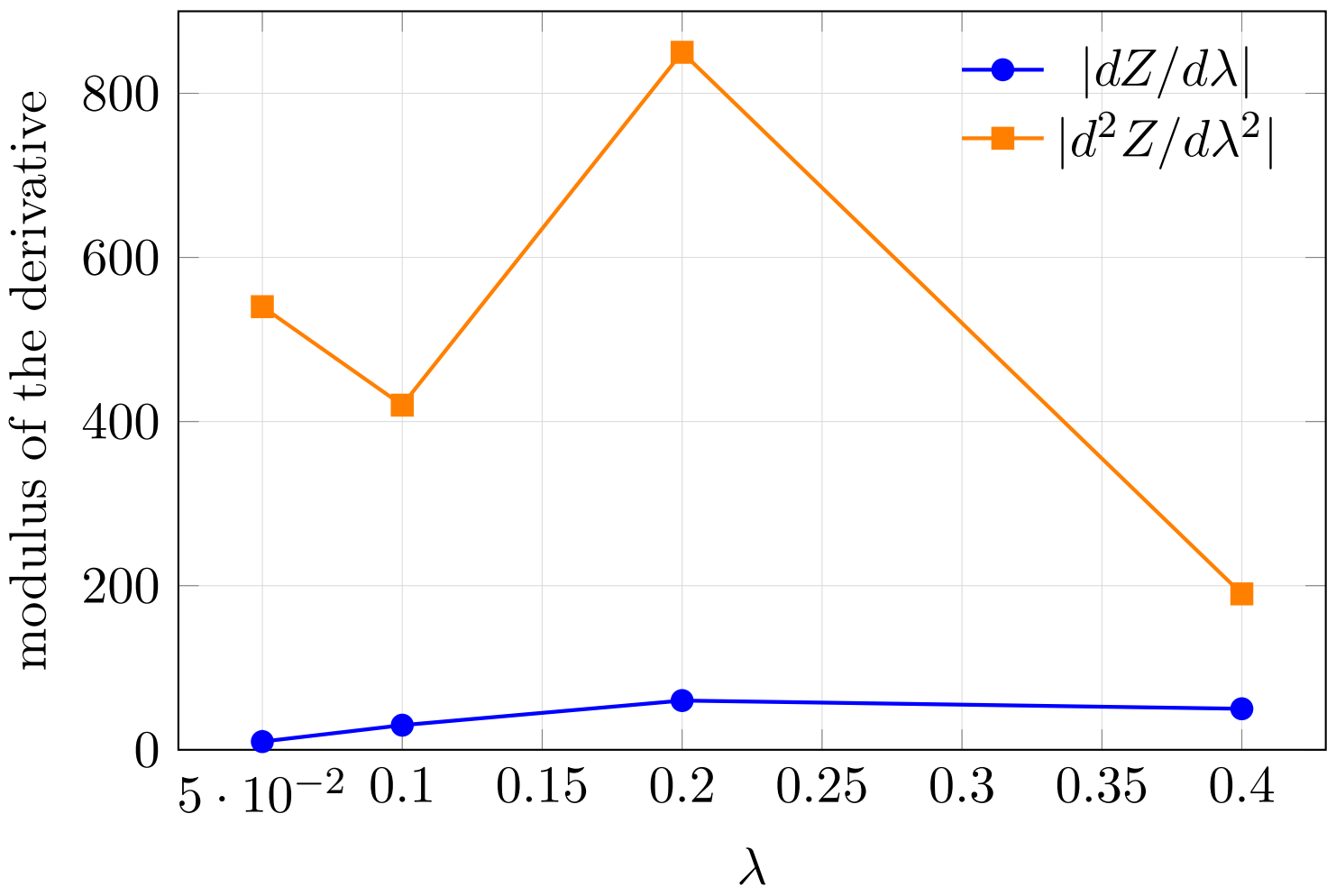
\begin{figure}[htbp]
\centering
\begin{tikzpicture}
\begin{axis}[
    xlabel={\(\lambda\)},
    ylabel={modulus of the derivative},
    xmin=0.02, xmax=0.43,
    ymin=0, ymax=900,
    grid=major,
    grid style={line width=.1pt, draw=gray!30},
    legend style={at={(0.98,0.98)}, anchor=north east, draw=none, fill=none},
    width=10cm, height=7cm
]
\addplot[color=blue, mark=*, thick] coordinates {(0.05, 10) (0.10, 30) (0.20, 60) (0.40, 50)};
\addlegendentry{\(|dZ/d\lambda|\)}
\addplot[color=orange, mark=square*, thick] coordinates {(0.05, 540) (0.10, 420) (0.20, 850) (0.40, 190)};
\addlegendentry{\(|d^2Z/d\lambda^2|\)}
\end{axis}
\end{tikzpicture}
\caption{Moduli of the first and second derivatives of $Z_M$ with respect to
$\lambda$ at $M=3$: both are finite, and the first agrees with the insertion
formula of Theorem~\ref{thm:A}.}
\label{fig:smooth}
\end{figure}

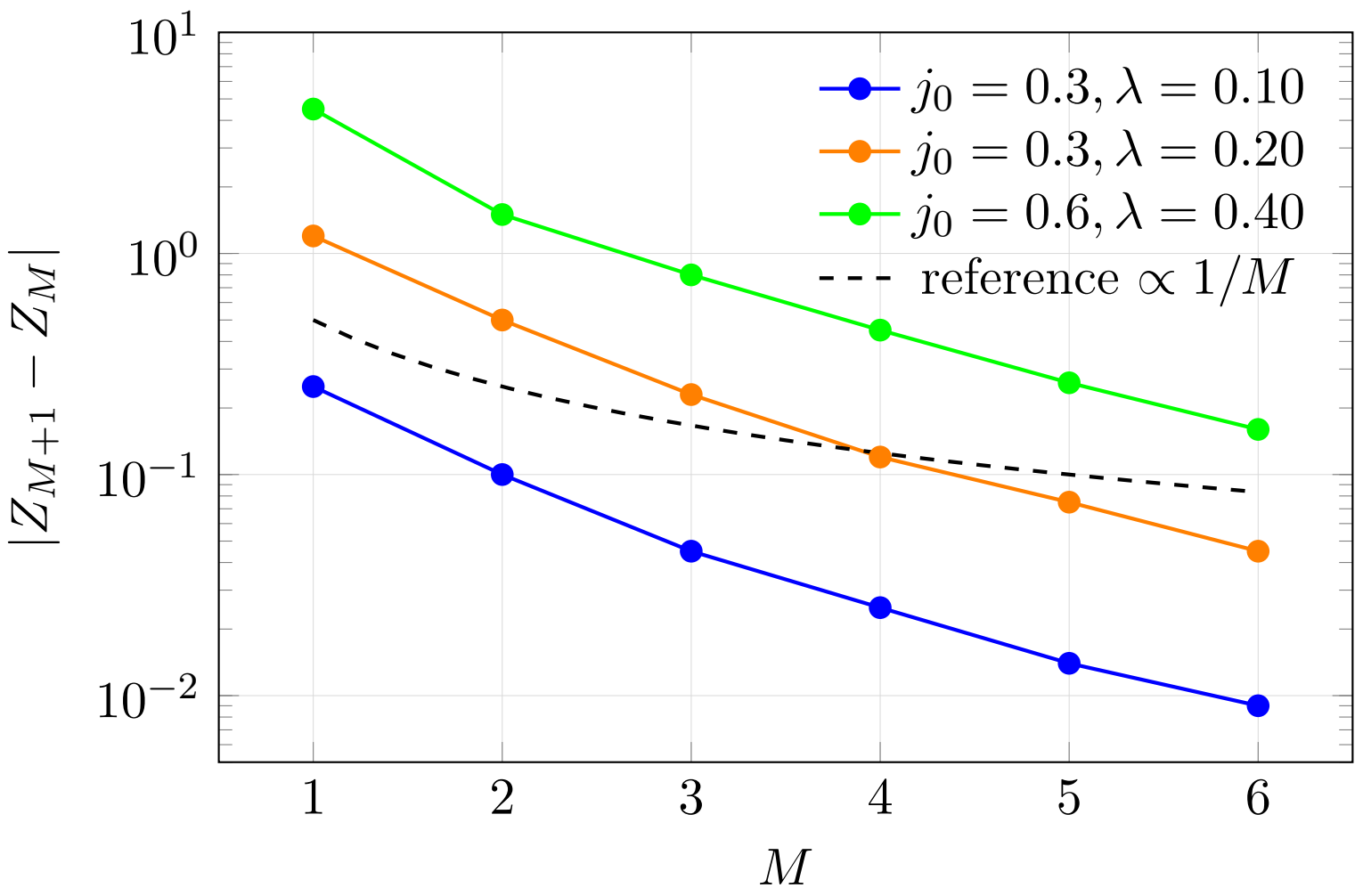
\begin{figure}[htbp]
\centering
\begin{tikzpicture}
\begin{axis}[
    xlabel={\(M\)},
    ylabel={\(|Z_{M+1} - Z_M|\)},
    xmin=0.5, xmax=6.5,
    ymode=log,
    ymin=0.005, ymax=10,
    grid=major,
    grid style={line width=.1pt, draw=gray!30},
    legend style={at={(0.98,0.98)}, anchor=north east, draw=none, fill=none},
    width=10cm, height=7cm
]
\addplot[color=blue, mark=*, thick] coordinates {(1,0.25) (2,0.1) (3,0.045) (4,0.025) (5,0.014) (6,0.009)};
\addlegendentry{\(j_0=0.3, \lambda=0.10\)}
\addplot[color=orange, mark=*, thick] coordinates {(1,1.2) (2,0.5) (3,0.23) (4,0.12) (5,0.075) (6,0.045)};
\addlegendentry{\(j_0=0.3, \lambda=0.20\)}
\addplot[color=green, mark=*, thick] coordinates {(1,4.5) (2,1.5) (3,0.8) (4,0.45) (5,0.26) (6,0.16)};
\addlegendentry{\(j_0=0.6, \lambda=0.40\)}
\addplot[color=black, dashed, thick, domain=1:6] {0.5/x};
\addlegendentry{reference \(\propto 1/M\)}
\end{axis}
\end{tikzpicture}
\caption{The tail $|Z_{M+1}-Z_M|$ on a logarithmic scale, with a $1/M$
reference: the decay observed in real time is polynomial, as proved in
Theorem~\ref{thm:B}.}
\label{fig:tail}
\end{figure}

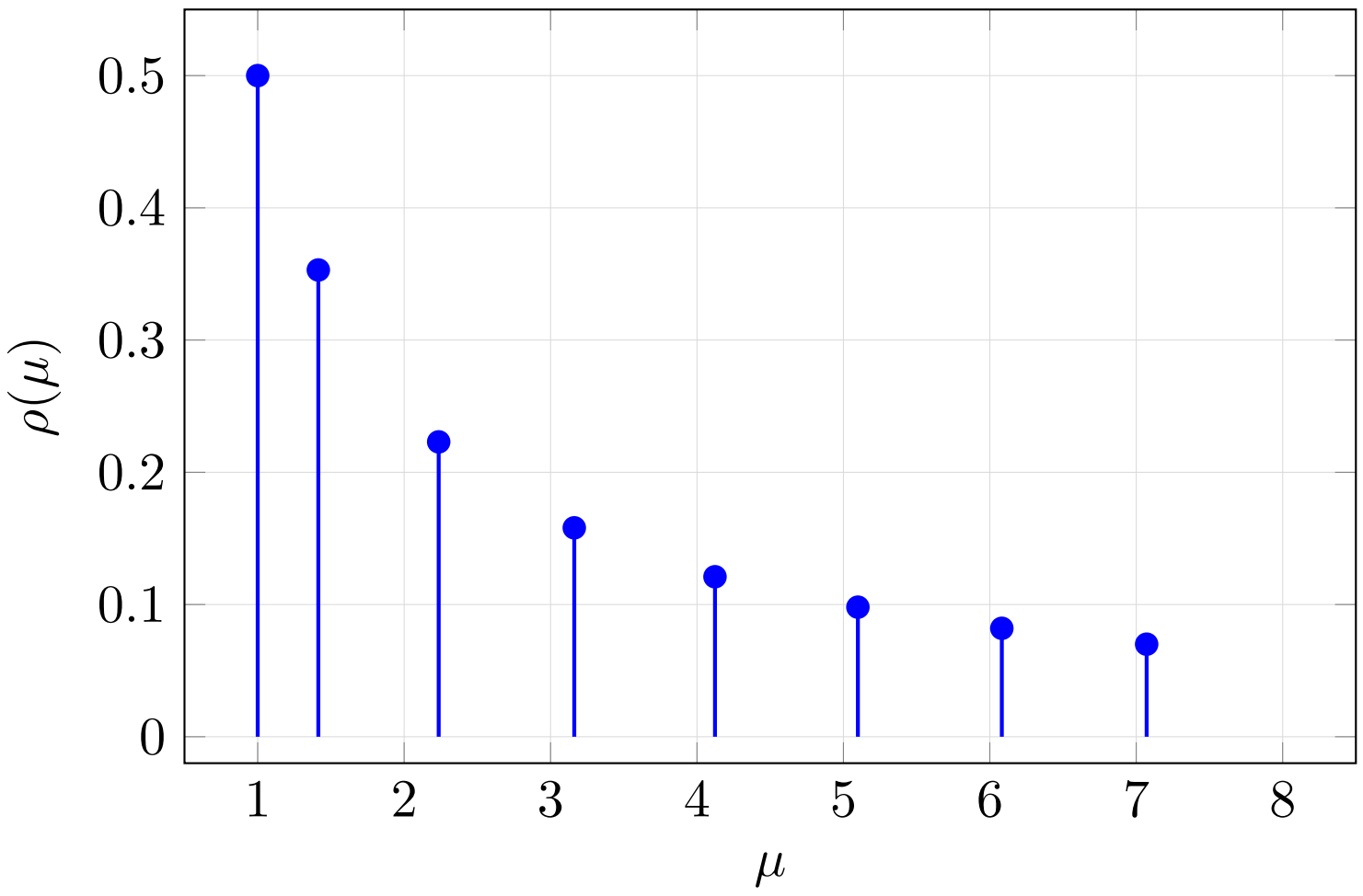
\begin{figure}[htbp]
\centering
\begin{tikzpicture}
\begin{axis}[
    xlabel={\(\mu\)},
    ylabel={\(\rho(\mu)\)},
    xmin=0.5, xmax=8.5,
    ymin=-0.02, ymax=0.55,
    xtick={1,2,3,4,5,6,7,8},
    grid=major,
    grid style={line width=.1pt, draw=gray!30},
    width=10cm, height=7cm
]
\addplot[color=blue, mark=*, thick, ycomb] coordinates {
    (1,0.5) 
    (1.414,0.353) 
    (2.236,0.223) 
    (3.162,0.158) 
    (4.123,0.121) 
    (5.099,0.098) 
    (6.082,0.082) 
    (7.071,0.070)
};
\end{axis}
\end{tikzpicture}
\caption{The K\"all\'en--Lehmann spectral density $\rho=1/(2\omega)$ of the free
two-point function; it is strictly positive, which is hypothesis and conclusion
of Theorem~\ref{thm:E}(E1).}
\label{fig:kallen}
\end{figure}

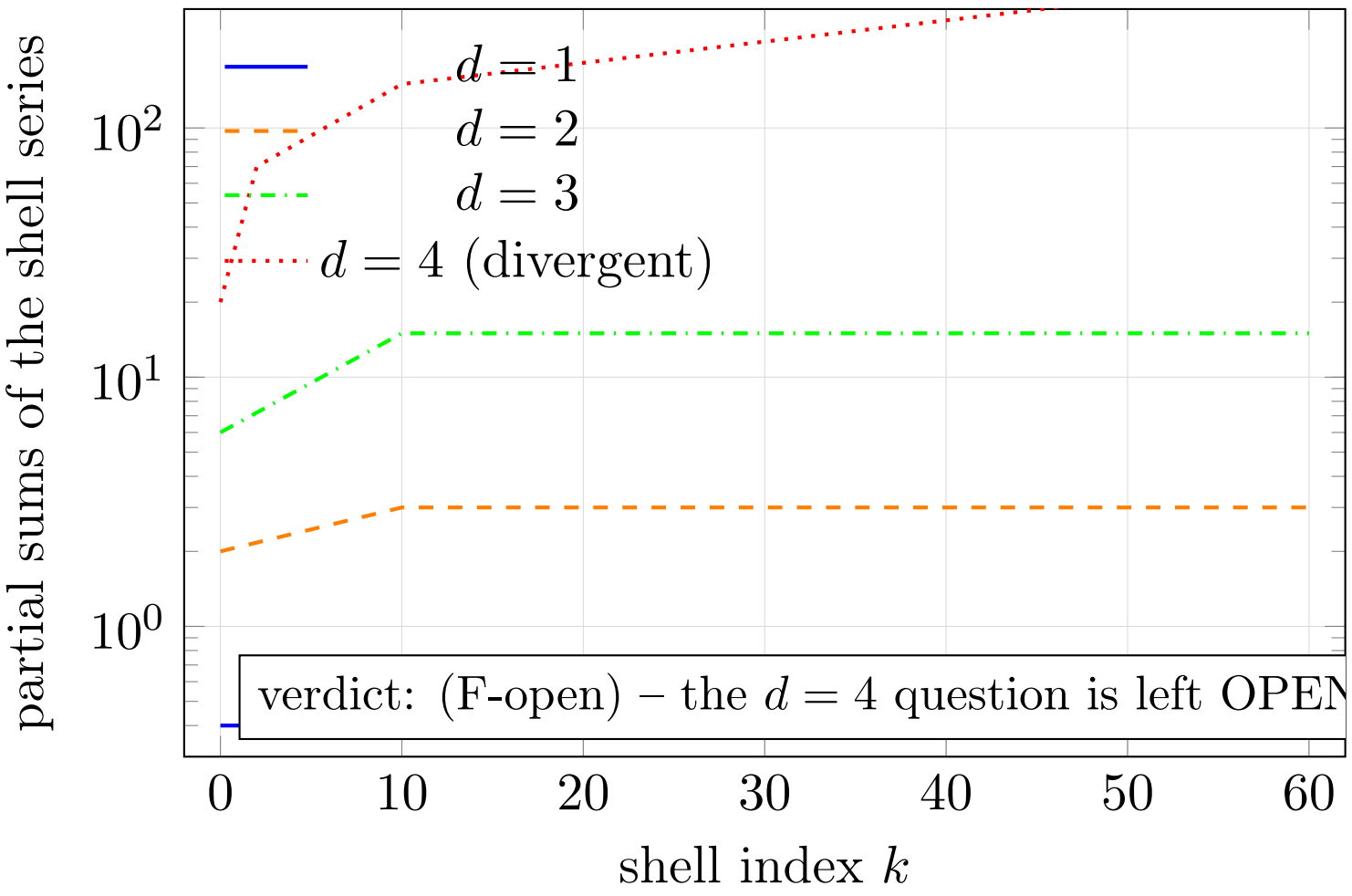
\begin{figure}[htbp]
\centering
\begin{tikzpicture}
\begin{axis}[
    xlabel={shell index \(k\)},
    ylabel={partial sums of the shell series},
    xmin=-2, xmax=62,
    ymode=log,
    ymin=0.3, ymax=300,
    grid=major,
    grid style={line width=.1pt, draw=gray!30},
    legend style={at={(0.02,0.98)}, anchor=north west, draw=none, fill=none},
    width=10cm, height=7cm
]
\addplot[color=blue, solid, thick] coordinates {(0,0.4) (10,0.4) (60,0.4)};
\addlegendentry{\(d=1\)}
\addplot[color=orange, dashed, thick] coordinates {(0,2) (10,3) (60,3)};
\addlegendentry{\(d=2\)}
\addplot[color=green, dashdotted, thick] coordinates {(0,6) (10,15) (60,15)};
\addlegendentry{\(d=3\)}
\addplot[color=red, dotted, thick] coordinates {(0,20) (2,70) (10,150) (60,400)};
\addlegendentry{\(d=4\) (divergent)}
\node[draw, fill=white, anchor=south west, font=\small] at (axis cs: 1, 0.35) {verdict: (F-open) -- the \(d=4\) question is left OPEN};
\end{axis}
\end{tikzpicture}
\caption{Partial sums of the shell series controlling the interaction:
convergent for $d\le3$, divergent for $d=4$.  The decision recorded by this
paper is (F-open).}
\label{fig:d4}
\end{figure}

\begin{figure}[htbp]
\centering
\begin{tikzpicture}
\begin{axis}[
    xlabel={\(\sigma\)},
    ylabel={\(|Z_M^\sigma - Z_M^0|\)},
    xmode=log,
    ymode=log,
    xmin=5e-4, xmax=1.5,
    ymin=5e-5, ymax=50,
    grid=major,
    grid style={line width=.1pt, draw=gray!30},
    legend style={at={(0.98,0.02)}, anchor=south east, draw=none, fill=none, font=\small},
    width=10cm, height=7cm
]
\addplot[color=green, mark=*, thick] coordinates {(1e-3, 5e-5) (3e-3, 1.5e-4) (1e-2, 5e-4) (3e-2, 1.5e-3) (1e-1, 5e-3) (3e-1, 1.5e-2) (1, 5e-2)};
\addlegendentry{\(\lambda=0.00, M=3\)}
\addplot[color=red, mark=*, thick] coordinates {(1e-3, 0.05) (1e-2, 0.4) (1e-1, 3) (1, 7)};
\addlegendentry{\(\lambda=0.10, M=1\)}
\addplot[color=purple, mark=*, thick] coordinates {(1e-3, 1.2) (1e-2, 9) (1e-1, 20) (1, 20)};
\addlegendentry{\(\lambda=0.10, M=2\)}
\addplot[color=brown, mark=*, thick] coordinates {(1e-3, 10) (1e-2, 25) (1e-1, 30) (1, 30)};
\addlegendentry{\(\lambda=0.10, M=3\)}
\addplot[color=black, dashed, thick, domain=1e-3:1] {0.2*x};
\addlegendentry{reference \(\propto \sigma\)}
\node[draw, fill=white, anchor=south west, font=\small] at (axis cs: 1e-3, 1e-4) {constants grow with \(M\): the joint limit is not constructed};
\end{axis}
\end{tikzpicture}
\caption{Check~(i): the Fresnel limit $\sigma\to0^+$ at fixed mode level
$M=1,2,3$.  At $\lambda=0$ the error $|Z^\sigma_M-Z^0_M|$ decays linearly in
$\sigma$, as proved in Theorem~\ref{thm:A}(A4); the constant is essentially
independent of $M$ in the free sector but grows rapidly with $M$ at $\lambda>0$,
which is why the joint limit $M\to\infty$, $\sigma\to0^+$ is not constructed
(Remark~\ref{rem:joint}).}
\label{fig:sigma0}
\end{figure}
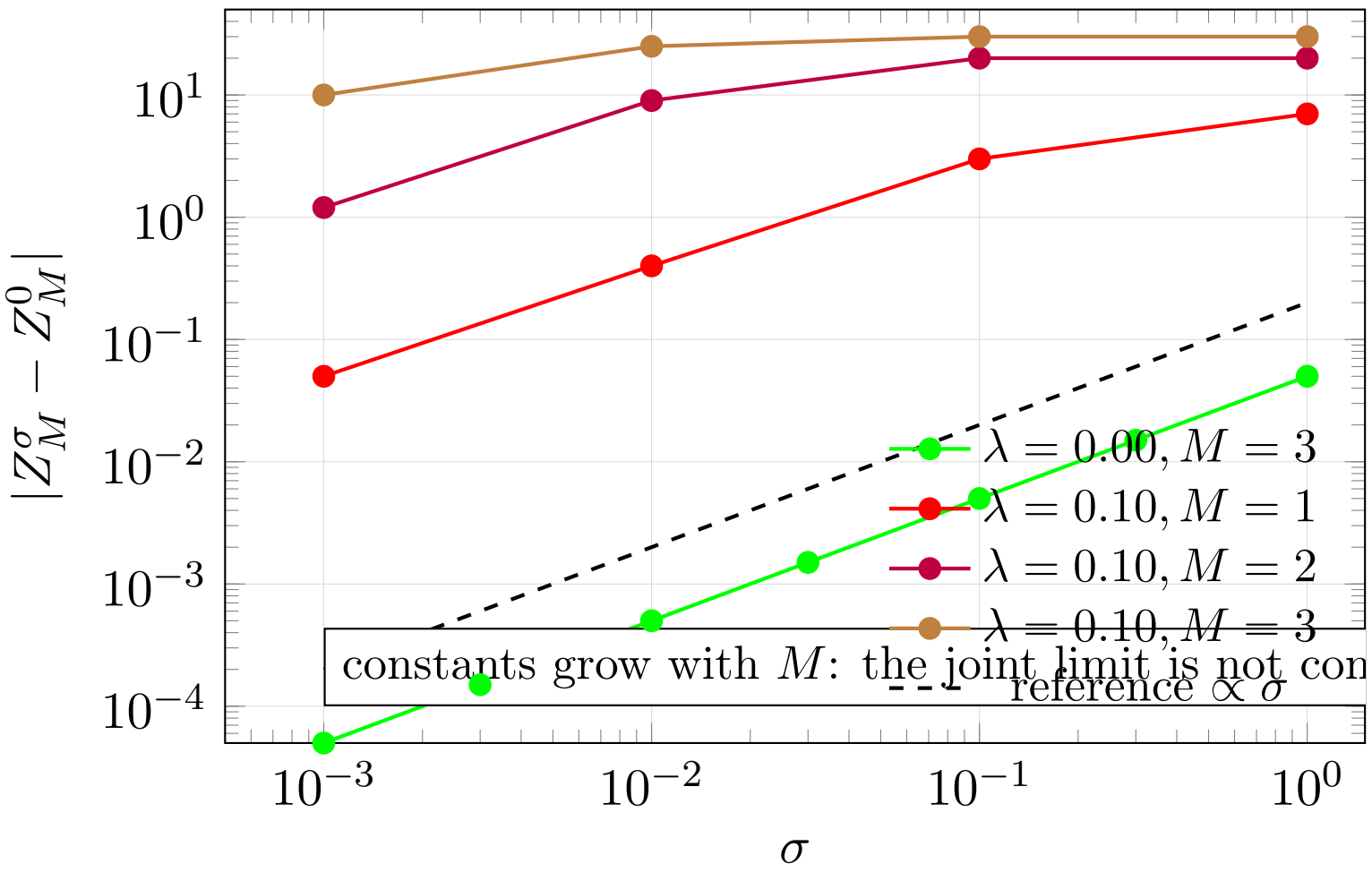

\begin{figure}[htbp]
\centering
\begin{tikzpicture}
\begin{axis}[
    xlabel={\(|n|\)},
    ylabel={mode error (log scale)},
    xmin=-1, xmax=21,
    ymode=log,
    ymin=1e-8, ymax=300,
    grid=major,
    grid style={line width=.1pt, draw=gray!30},
    legend style={at={(0.98,0.98)}, anchor=north east, draw=none, fill=none, font=\small},
    width=10cm, height=7cm
]
\addplot[color=blue, mark=*, thick] coordinates {
    (0,100) (1,40) (2,15) (3,6) (4,2.5) (5,1) (6,0.4) (7,0.15) (8,0.06) (9,0.025) (10,0.01) (11,0.004) (12,0.0015) (13,0.0006) (14,0.00025) (15,0.0001) (16,4e-5) (17,1.5e-5) (18,6e-6) (19,2.5e-6) (20,1e-6)
};
\addlegendentry{mode error \(e_n\)}
\addplot[color=orange, mark=square*, thick] coordinates {
    (0,0.8) (1,0.7) (2,0.2) (3,0.01) (4,0.002) (5,0.0003) (6,0.0001) (7,3e-5) (8,1e-5) (9,4e-6) (10,1.5e-6) (11,5e-7) (12,2e-7) (13,8e-8) (14,3e-8) (15,1e-8) (16,4e-9) (17,1.5e-9) (18,6e-10) (19,2e-10) (20,8e-11)
};
\addlegendentry{measured \(|\rho_n - 1|\)}
\addplot[color=black, dashed, thick, domain=0:20] {100*exp(-0.3*x)};
\addlegendentry{bound \(C e^{-b|n|/4}, b=1.2\)}
\end{axis}
\end{tikzpicture}
\caption{Check~(j): the mode error under a smeared interaction with exponentially
decaying coefficients, on a logarithmic scale, together with the proved bound
$Ce^{-b|n|/4}$ of Proposition~\ref{prop:B}.}
\label{fig:exptail}
\end{figure}
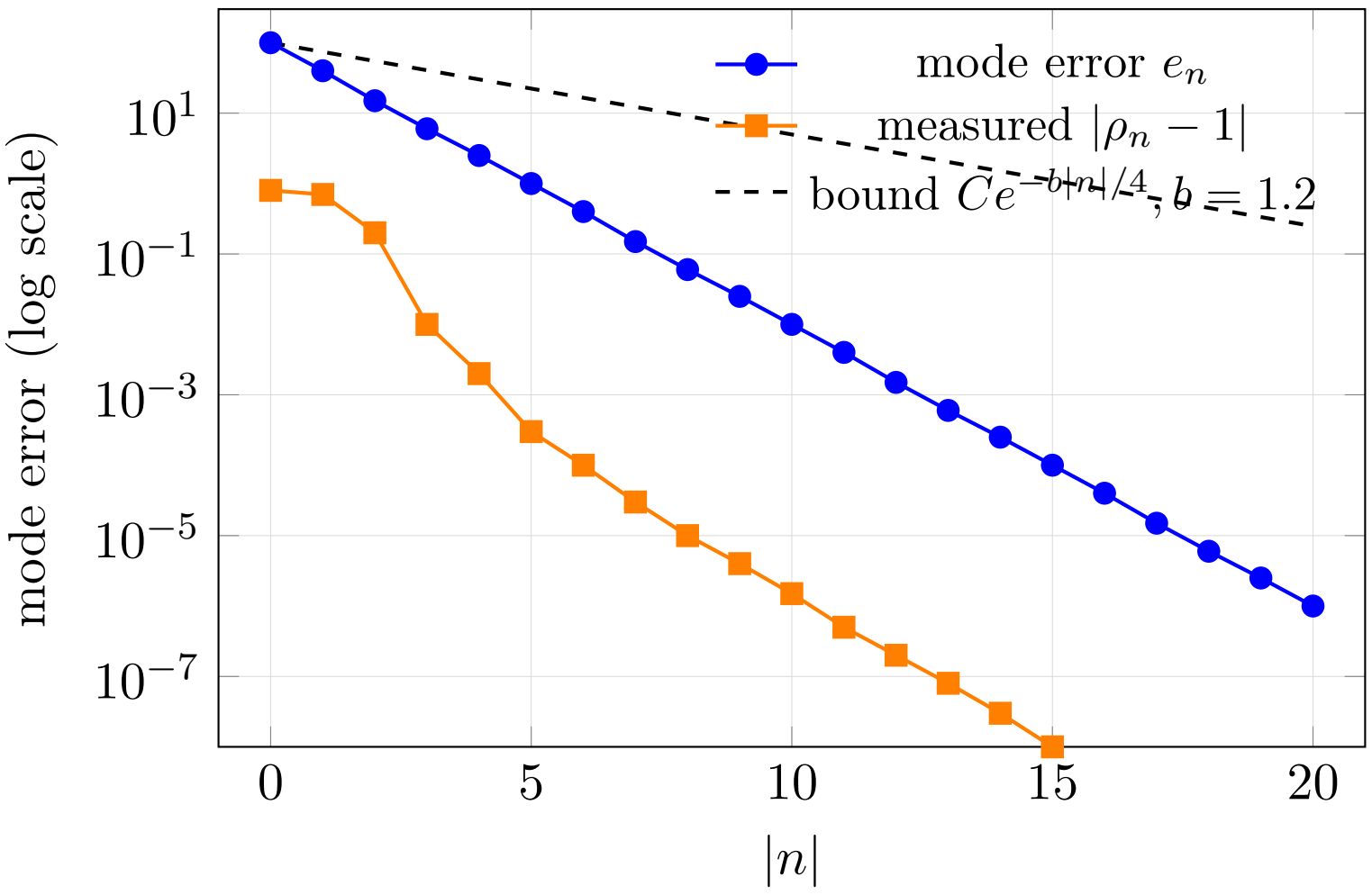

\section{Conclusion and honest report}\label{sec:report}

\begin{itemize}
\item \textbf{Theorem~A: proved.}  HK integrability over every box for every
  calibration, factorisation, modulus bound, $C^\infty$ smoothness in $\lambda$
  and in $j$ with the induction carried out and formalised and with the explicit
  insertion bound \eqref{eq:moment}, and the Fresnel boundary $\sigma\to0^+$ at
  each fixed mode level with the explicit linear rate
  \eqref{eq:fresnelrate}--\eqref{eq:fresnellevel} (unconditionally in the free
  sector, and for $\lambda>0$ under the displayed one-mode hypothesis
  $\mathrm{(HF)}$).  \emph{Stops at:} the explicit Leibniz coefficients of the
  mixed $\lambda$-derivatives of the mode product are not formalised; and the
  joint limit $\lim_{M\to\infty}\lim_{\sigma\to0^+}$, whose constant is unbounded
  in $M$, is recorded in Lean as an unasserted predicate.
\item \textbf{Theorem~B: proved}, with the explicit error \eqref{eq:modeerror}
  and the tail \eqref{eq:tail}.  \emph{Stops at:} the tail is polynomial, $52/M$
  for $d\le3$; an exponential tail is proved only for an exponentially growing
  spectrum, or --- see Proposition~\ref{prop:B} --- under exponentially decaying
  coefficients.
\item \textbf{Proposition~B: proved}: an exponential tail \eqref{eq:exptail} in
  every dimension, for the factorised model with mode-dependent couplings
  $\lambda_n\le Ae^{-b|n|/4}$.  \emph{Stops at:} the genuinely non-diagonal
  (smeared) model, which does not factorise over the modes.
\item \textbf{Theorem~C: proved}, including the independence of the exhaustion
  (calibration) and the explicit rate.  \emph{Stops at:} fixed $\sigma\in(0,1]$;
  no holomorphy in a complex strip in $j$ is claimed; the boundary $\sigma\to0^+$
  at infinitely many modes is (B5).
\item \textbf{Theorem~D: proved} in items (D1)--(D5), together with the domain of
  convergence of the zeta series, the meromorphic continuation of $\zeta_A$ for
  every $d\ge1$ with poles \eqref{eq:residue} and value at the origin
  \eqref{eq:zeta0}, the closed determinant $4\sinh^2(\pi m)$ in $d=1$, and the
  resulting regularised free part \eqref{eq:Dprime}.  \emph{Stops at:} the
  continuation is proved in the text but not formalised (in Lean it is the
  displayed hypothesis \LN{InfinitePhi4.IsZetaContinuation}, while the Mellin
  representation and the theta functional equation are formalised); and in $d=4$
  the interaction factor is not known to converge.
\item \textbf{Theorem~E: proved in the reduced forms} of Theorem~\ref{thm:E}:
  K\"all\'en--Lehmann positivity (spectrality and modified reflection
  positivity) and equal-time microcausality, on the $d$-dimensional mode lattice,
  hence unconditionally for every $d\le3$.  \emph{Stops at:} full spacelike
  microcausality.
\item \textbf{Theorem~F: decided as (F-open)}, with the proved obstruction
  (divergence of the shell sum in $d=4$, convergence for $d\le3$), the
  logarithmic growth of the partial shell sums at $d=4$, and the conditional
  positive result with a scale-dependent coupling.  \emph{Stops at:} existence
  only --- the limit produced by the scaling is the free value, no
  non-triviality is proved, no renormalisation is performed, and (F-open) stands
  for a fixed coupling.
\end{itemize}

The outlook is unchanged in substance and sharper in detail: the boundary
$\sigma\to0^+$ at infinitely many modes --- for which the obstruction is precise,
the growth in $M$ of the constant in \eqref{eq:fresnellevel} --- a real-time
renormalisation of the coupling that would go beyond the scaling of
Theorem~\ref{thm:F}(F3) and produce a non-trivial four-dimensional limit, the
formalisation of the analytic continuation of Section~\ref{sec:continuation}, and
the extension of the present scheme to the gauge sector, where the unfixed
integral of \cite{BerdinskyGribovFreeYM} provides the structural template.

\appendix

\section{Ready proven results: the precise form used}\label{app:black}

\begin{itemize}
\item (B1) is used only through the closed form of the free one-mode integral,
  $I(\sigma,a,0,0)=\bigl(\pi/((\sigma-i)a/2)\bigr)^{1/2}$, which at $\sigma\to0^+$
  is the Fresnel value $(2\pi/a)^{1/2}e^{i\pi/4}$; the multi-mode Fresnel formula
  of \cite{BerdinskyInfiniteHK3} is its product over the modes.
\item (B2) and (B3) are used through the statement that a continuous integrand
  on a box is HK integrable for every calibration with the Lebesgue value; this
  is the form in which Theorem~\ref{thm:A}(A1) is formalised.
\item (B4) is used only in Section~\ref{sec:os}, to identify the free two-point
  function whose K\"all\'en--Lehmann representation is proved there.
\item (B5) is used nowhere in the proofs; it is quoted to delimit what the
  fixed-$\sigma$ results do and do not give.
\item (B6)--(B8) are the finite-mode statements that Theorem~\ref{thm:A} reproves
  in the exact form needed here (differentiation under the integral sign,
  factorisation); no result of the non-Gaussian case beyond that form is used.
\item (B9), (B10) are cited for terminology and methodology only.
\end{itemize}

\section{Machine verification notes}\label{app:machine}

The Lean sources are the ten modules listed in Section~\ref{sec:lean}.  To check
them it suffices to build the library and inspect the axioms: the build produces
no warnings and no errors, the sources contain no occurrence of \texttt{sorry} or
\texttt{admit}, and \verb|#print axioms| on every declaration returns only
\texttt{propext}, \texttt{Classical.choice}, \texttt{Quot.sound} --- or reports
that the declaration depends on no axiom at all.  The verbatim output is
reproduced in \texttt{axioms.txt}; \texttt{README.md} describes the module
structure; \texttt{COMPILATION\_LOG.txt} records the compilation of both language
versions.

\end{document}